\documentclass[prd,floatfix,preprintnumbers,nofootinbib,superscriptaddress]{revtex4}

\usepackage{graphicx}
\usepackage{amsmath}
\usepackage{amsfonts}
\usepackage{amssymb}
\usepackage{color}
\usepackage{subfigure}
\usepackage{epsfig}
\usepackage{morefloats}
\usepackage{multirow}
\usepackage{graphicx,booktabs}
\usepackage{mathrsfs}
\usepackage{txfonts}
\usepackage{indentfirst}
\usepackage{graphicx,booktabs}
\usepackage{longtable,lscape}
\usepackage[colorlinks, citecolor=blue,anchorcolor=red,menucolor=red, linkcolor=red,filecolor=red,urlcolor=blue,frenchlinks=red]{hyperref}

\newcommand{\vsig}{\mbox{\boldmath$\sigma$\unboldmath}}

\usepackage{comment}

\begin{document}

\title{Probing excited $\Xi_c$ baryons via the weak decays $\Xi_b^{0(-)}\to\Xi_c^{(*)+(0)}h^-$ in the constituent quark model }

\author{Kai-Lei Wang}\email{wangkaileicz@foxmail.com}
\affiliation{Department of Physics,
Changzhi University, Changzhi, Shanxi 046011, China}
\affiliation{Institute of Theoretical Physics and State Key Laboratory
of Quantum Optics and Quantum Optics Devices, Shanxi University, Taiyuan, Shanxi 030006, China}

\author{Wen-Fei Wang}\email{wfwang@sxu.edu.cn}
\affiliation{Institute of Theoretical Physics and State Key Laboratory of Quantum Optics and Quantum Optics Devices, Shanxi University, Taiyuan, Shanxi 030006, China}

\author{Xian-Hui Zhong}\email{zhongxh@hunnu.edu.cn}
\affiliation{Synergetic Innovation Center for Quantum Effects and
Applications, Hunan Normal University, Changsha 410081,
China}
\affiliation{Department of Physics, Hunan Normal University, and Key
Laboratory of Low-Dimensional Quantum Structures and Quantum Control
of Ministry of Education, Changsha 410081, China }

\date{\today}

%%%%==============================================================================================%%%%

\begin{abstract}

The color-favored two-body nonleptonic decays $\Xi_b^{0(-)}\to\Xi_c^{(*)+(0)}h^-$ are studied in a constituent quark model.
The results indicate production branching fractions of order
$10^{-3}$ for several excited $\lambda$-mode $\Xi_c$ states associated with a pion or a rho meson emitting. Combining the spectroscopic information with their productions in the weak decay processes, the interpretations of $\Xi_c(2790,2815)$ as $1P$ states, $\Xi_c(2970)$
as $2S$ wave states,  $\Xi_c(3055,3080)$ as $1D$ states are discussed.
The higher $2P$, $1F$, $3S$, and $2D$ states belonging to $\bar{\mathbf{3}}_F$ representation  may
 have good potentials to be established via the weak decays of $\Xi_b^{0(-)}$ associated with a $\pi^-$/$\rho^-$ meson emitting.

\end{abstract}


\maketitle

%%%%==============================================================================================%%%%

\section{Introduction}

A central goal of hadron spectroscopy is to identify missing hadrons and to understand the internal structure of the observed states~\cite{Klempt:2009pi,Crede:2013kia,
Chen:2016spr,Eichmann:2016yit,Cheng:2021qpd,Chen:2022asf}.
From the {\it Review of Particle Physics}, one can see a number of excited $\Xi_c$ baryons, $\Xi_c(2645)^{0(+)}$,
$\Xi_c(2790)^{0(+)}$, $\Xi_c(2815)^{0(+)}$, $\Xi_c(2882)^0$, $\Xi_c(2923)^{0(+)}$, $\Xi_c(2930)^{0(+)}$, $\Xi_c(2970)^{0(+)}$,
$\Xi_c(3055)^{0(+)}$, $\Xi_c(3080)^{0(+)}$, and $\Xi_c(3123)^+$, have been observed in experiments~\cite{pdg}.
Except for the $\Xi_c(2645)^{0(+)}$, $\Xi_c(2790)^{0(+)}$, $\Xi_c(2815)^{0(+)}$, $\Xi_c(2970)^{0(+)}$, and $\Xi_c(3055)^{0(+)}$ states, whose spin-parity quantum numbers have been determined~\cite{pdg,Belle:2020tom,LHCb:2024eyx}, the quantum numbers of the remaining $\Xi_c$ states are still unknown.
Based on the flavor symmetry of the two light quarks, the $\Xi_c$ baryons with quark content $csn$ (with $n=u,d$) are classified into the flavor antitriplet $\bar{\mathbf{3}}_F$ and sextet $\mathbf{6}_F$.
On the theoretical side, the excited $\Xi_c$ baryon spectrum has been extensively studied in literature~\cite{SilvestreBrac:1996bg,Cheng:2006dk,Roberts:2007ni,Ebert:2007nw,
Chen:2007xf,Valcarce:2008dr,Jimenez-Tejero:2009cyn,Ebert:2011kk,
Liu:2012sj,Chen:2014nyo,Chen:2015kpa,Cheng:2015naa,Shah:2016mig,Chen:2016iyi,Chen:2016phw,Wang:2017kfr,Ye:2017yvl,
Ye:2017dra,Chen:2017sci,Yao:2018jmc,Agaev:2020fut,Arifi:2021orx,Kim:2020imk,Bahtiyar:2020uuj,Li:2022xtj,
Garcia-Tecocoatzi:2022zrf,Hu:2025brq,Luo:2025sns,Luo:2025jpn}.
Within the conventional three-quark picture, the $\Xi_c(2645)^{0(+)}$, $\Xi_c(2882)^0$, $\Xi_c(2923)^{0(+)}$, and $\Xi_c(2930)^{0(+)}$ states are often assigned to the $\mathbf{6}_F$ representation~\cite{Wang:2020gkn,Hu:2020zwc,Luo:2025sns,Lu:2020ivo,Yang:2020zjl,Agaev:2020fut,
Hu:2025brq,Zhang:2026ugd,Luo:2026elv,Wang:2026uvg}. In the flavor-antitriplet $\bar{\mathbf{3}}_F$ family,
the $\Xi_c(2790)$ and $\Xi_c(2815)$ resonances are regularly interpreted as the two $\lambda$-mode $1P$ states with $J^P=1/2^-$ and $3/2^-$~\cite{Roberts:2007ni,Ebert:2011kk,Chen:2014nyo,
Chen:2015kpa,Cheng:2015naa,Wang:2017kfr,
Ye:2017yvl,Hu:2020zwc,Arifi:2021orx,Garcia-Tecocoatzi:2022zrf,Li:2022xtj,
Luo:2023sne,Jakhad:2023mni,Hu:2025brq,Wang:2026uvg,Liu:2012sj}. The $\Xi_c(3055)$ and $\Xi_c(3080)$ resonances may correspond to
the two $\lambda$-mode $1D$ states with $J^P=3/2^+$ and $5/2^+$~\cite{Roberts:2007ni,Valcarce:2008dr,Ebert:2011kk,
Chen:2014nyo,Liu:2012sj,Chen:2015kpa,Cheng:2015naa,Chen:2016iyi,Chen:2016phw,Shah:2016mig,
Zhao:2016qmh,Chen:2017aqm,Wang:2017vtv,Ye:2017dra,Yao:2018jmc,
Luo:2023sne,Jakhad:2023mni,Hu:2025brq,Wang:2026uvg}. The $\Xi_c(2970)$ may be the $\lambda$-mode $2S$ state with $J^P=1/2^+$~\cite{Chen:2014nyo,Cheng:2015naa,Chen:2016iyi,
Ye:2017dra,Gandhi:2019bju,Arifi:2020yfp,Zhao:2020tpf,
Arifi:2021orx,Luo:2023sne,Jakhad:2023mni,Hu:2025brq,
Gamboa-Goni:2026qes,Wang:2020mxk,Wang:2026uvg}, while $\Xi_c(3123)^+$ may be a higher excitation, such as a $\lambda$-mode $2P$ state~\cite{Chen:2014nyo,Yang:2023fsc}. Other assignments have also been proposed based on the mass spectrum and strong-decay analyses~\cite{Ye:2017dra,Hu:2025brq,Liu:2012sj,Weng:2024roa,Wang:2026uvg,Mao:2017wbz,Valcarce:2008dr}.
To better understand the nature of these observed $\Xi_c$ resonances and to establish a more complete spectrum,
further studies in both theory and experiment are required.

The weak decays $\Xi_b^{0(-)}\to\Xi_c^{(*)+(0)}h^-$, where $h^-$ is the meson $\pi^-,\rho^-,K^-,K^{*-},D^-,D^{*-},D_s^-$ or $D_s^{*-}$,
provide a promising platform for investigating excited $\Xi_c$ states. Notably, the LHCb Collaboration has recently demonstrated the potential of
$\Xi_b$ weak decays for studying the excited $\Xi_c$ baryon spectrum.  For example, following the first
measurements of the $\Xi_b^0\to\Xi_c^+D_s^-$ and $\Xi_b^-\to\Xi_c^0D_s^-$
decays at LHCb~\cite{LHCb:2023Ds}, an amplitude analysis of $\Xi_b^{0(-)}\to\Xi_c(3055)^{+(0)}\pi^-$
recently established $J^P=3/2^+$ for both charged $\Xi_c(3055)$ states~\cite{LHCb:2024eyx}.
On the theoretical side, two-body nonleptonic decays of bottom baryons have been investigated in several studies~\cite{Cheng:1996cs,Gutsche:2018utw,Zhao:2018zcb}.
In particular, studies of the color-allowed $\Xi_b\to\Xi_c^{(*)}h^-$ decays within the light-front quark model have mainly focused on the ground and low-lying excited $\Xi_c$ states, such as $\Xi_c(2790)$, $\Xi_c(2815)$, and $\Xi_c(2970)$~\cite{Chua:2018ColorAllowed,Chua:2019yqh,Li:2021kfb,Li:2022Xi2815}. However, higher radial and orbital excitations remain less explored. A systematic investigation of these states in $\Xi_b$ weak decays is therefore important for understanding their production mechanisms and spectroscopic properties.

In this work, we shall study the two-body nonleptonic decays $\Xi_b\to\Xi_c^{(*)}h^-$ within the constituent quark model. We note that in the weak decay of $\Xi_b^{0(-)}$, the $b\to c$ transition leaves the light $sn$ quarks pair as spectators, hence, the antisymmetric flavor wave function of the initial $\Xi_b$ has no overlap with the symmetric one of a $\mathbf{6}_F$ $\Xi_c^{(*)}$ state. Furthermore, transitions to pure $\rho$-mode excitations are forbidden by the orthogonality of the initial and final $\rho$-mode wave functions in the simple harmonic-oscillator picture. Therefore, we will restrict our analysis to the ground $\Xi_c$ state belonging to $\bar{\mathbf{3}}_F$ and its $\lambda$-mode excitations.
We shall first predict branching fractions for the ground and established excited $\Xi_c$ states to test their conventional three-quark assignments against future measurements, and then estimate production rates for higher excitations, particularly the predicted $2P$ and $1F$ states, to identify promising channels for future searches. The framework adopted in this work has been widely applied to the
hadronic weak decays of singly and doubly charmed
baryons~\cite{Niu:2020gjw,Wang:2022zja,Niu:2021qcc,Niu:2025XiWeak,
Niu:2026ssi,Zeng:2022egh,Li:2025mxz,Li:2025noz,Li:2026kxp}
and charmed mesons~\cite{Cao:2023csx,Wang:2026ghd},
as well as to weak radiative decays~\cite{Niu:2020aoz,Cao:2023gfv}
and weak decays of the $\Omega$ hyperon~\cite{Cao:2026llx}.
More recently, this framework has also been extended to describe
the weak decays of singly bottomed
baryons~\cite{Wang:2025pcs,Wang:2024ozz,Wang:2026dkd}. Related quark model approaches have also been used for semileptonic decays of heavy $\Lambda_Q$ and $\Omega_Q$ baryons~\cite{Pervin:2006ie,Pervin:2005ve}.

This paper is organized as follows. In Sec.~\ref{MODEL}, we introduce the theoretical framework. The numerical results and their phenomenological implications are presented and discussed in Sec.~\ref{DISSCUS}. Finally, a summary is given in Sec.~\ref{SUM}.

%%%%==============================================================================================%%%%

\section{framework}\label{MODEL}

\subsection{Model}

%%========================================Fig-1
\begin{figure}[htbp]
\centering
\includegraphics[width=0.35\textwidth]{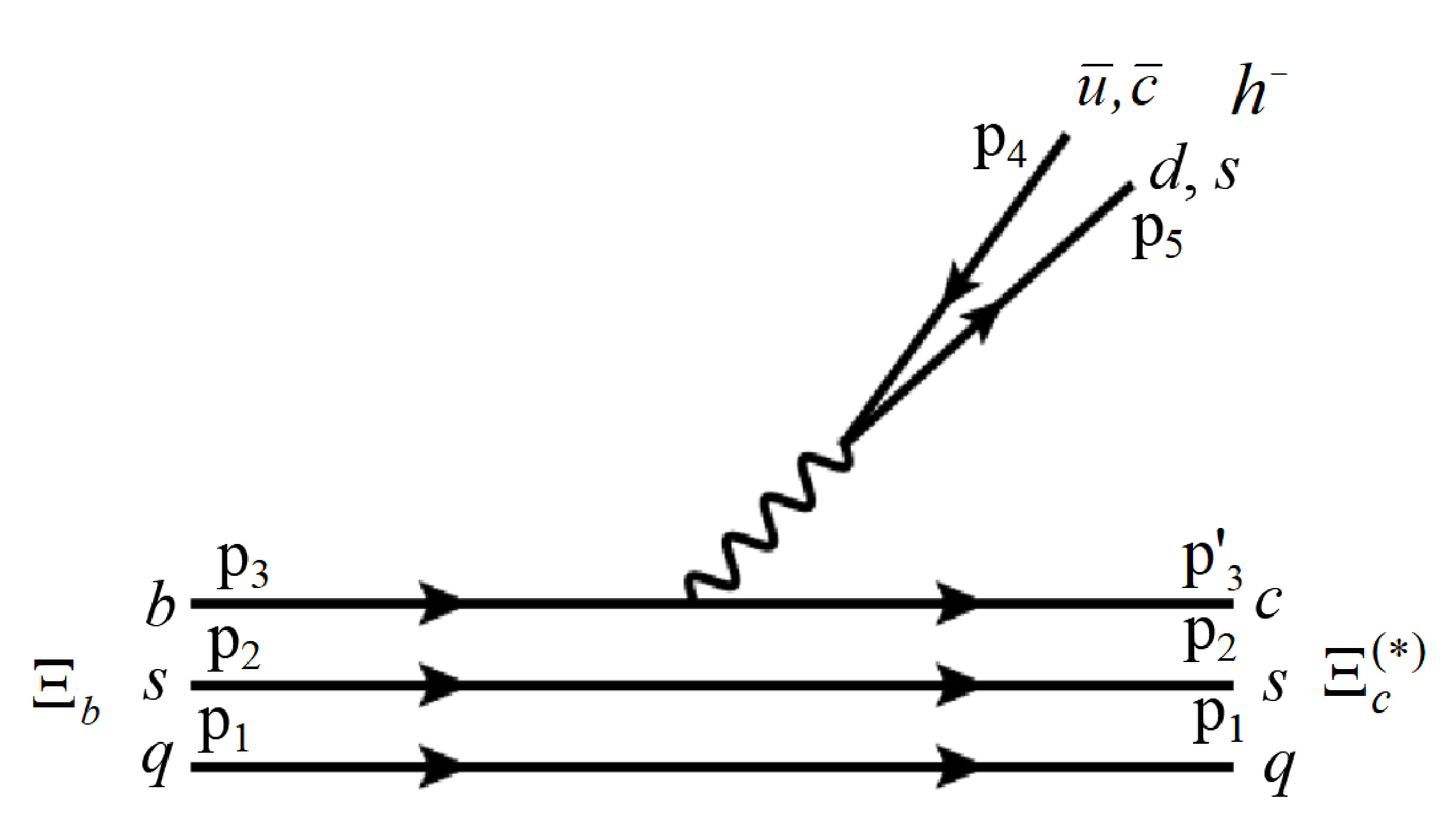}    \vspace{-0.0 cm}
\caption{Feynman diagram for the nonleptonic weak decays $\Xi_b \rightarrow \Xi_c^{(\ast)} h^-$ at quark level.}\label{tu}
\end{figure}
%%========================================Fig-1

In our previous work, we studied the $\Lambda_b \to \Lambda_c^{(\ast)}h^-$ decays within the constituent quark model~\cite{Wang:2025pcs}. We extend the model to the $\Xi_b \to \Xi_c^{(\ast)}h^-$ decays in the present work. As shown in  Fig.~\ref{tu}, these decays are dominated by the $W$-emission Feynman diagram at quark level~\cite{Cheng:2021qpd}. Such a topology significantly simplifies the underlying weak-decay dynamics, making these channels particularly clean tests of theoretical predictions.
At the quark level, the process corresponds to $b\to c \bar{q}_4q_5$, where $\bar{q}_4q_5$ can be $\bar{u}d,\bar{u}s,\bar{c}d$, or $\bar{c}s$. The involved effective Hamiltonian is given by~\cite{Buchalla:1995vs}
\begin{eqnarray}\label{dww1}
H_W&=&\frac{G_F}{\sqrt{2}}V_{cb} V_{45}^{\ast} (c_1\mathcal{O}_1+c_2\mathcal{O}_2),
\end{eqnarray}
where $G_F$ is the Fermi constant,
$c_1$ and $c_2$ are the Wilson coefficients, $V_{cb}$ and
$V_{45}$ are the Cabibbo-Kobayashi-Maskawa matrix elements.
The current-current operators $\mathcal{O}_1$ and $\mathcal{O}_2$ are given by
\begin{eqnarray}\label{dww2}
\mathcal{O}_1&=&\bar{\psi}_{\bar{q}_{\beta}}\gamma_\mu(1-\gamma_5)\psi_{q_\beta}\bar{\psi}_{\bar{c}_\alpha}\gamma^\mu(1-\gamma_5)\psi_{b_\alpha},\\
\mathcal{O}_2&=&\bar{\psi}_{\bar{q}_\alpha}\gamma_\mu(1-\gamma_5)\psi_{q_\beta}\bar{\psi}_{\bar{c}_\beta}\gamma^\mu(1-\gamma_5)\psi_{b_\alpha},
\end{eqnarray}
with $\psi_{j_\delta}$ ($j=u/d/s/c/b$, $\delta=\alpha/\beta$) representing the $j$-th quark field with a color index $\delta$ in a meson or baryon.

Using the Fierz transformation in color space, the operator
$\mathcal{O}_2$ can be decomposed as~\cite{Buchalla:1995vs}
\begin{equation}
\mathcal{O}_2
=
\frac{1}{N_c}\mathcal{O}_1
+
2\sum_a
\bar{q}\gamma_{\mu}(1-\gamma_5)\frac{\lambda^a}{2}q\,
\bar{c}\gamma^{\mu}(1-\gamma_5)\frac{\lambda^a}{2}b,
\end{equation}
where $N_c=3$ is the number of colors and $\lambda^a$ are the
Gell-Mann matrices of the $SU(3)$ color group. The first and second
terms correspond to the color-singlet and color-octet configurations,
respectively. In the naive factorization approximation, the
factorizable matrix element of the color-octet term vanishes because
a color-octet current cannot directly create a color-singlet hadron
from the vacuum. Possible nonfactorizable QCD effects beyond naive
factorization can be phenomenologically incorporated by introducing
an effective color number $N_c^{\rm eff}$, such that
$\mathcal{O}_2\simeq\mathcal{O}_1/N_c^{\rm eff}$ at the level of
hadronic matrix elements. Consequently, the effective weak
Hamiltonian in Eq.~(\ref{dww1}) can be written as
\begin{eqnarray}\label{dww}
H_W
&=&
\frac{G_F}{\sqrt{2}}V_{cb}V_{45}^{\ast}
a_1^{\rm eff}\,\mathcal{O}_1,
\end{eqnarray}
where $a_1^{\rm eff}=c_1^{\rm eff}+c_2^{\rm eff}/N_c^{\rm eff}$
is an effective coefficient that incorporates the short-distance
Wilson coefficients as well as the phenomenological nonfactorizable effects.

%In the weak decay process of $b$ physics, due to the large $N_c^{eff}$ limit ($N_c^{eff}\to \infty$),  the contribution of $\mathcal{O}_2$ can be negligible. Therefore, we only consider the contribution of $\mathcal{O}_1$.
Considering  its parity behavior, $H_W$  can be decomposed into two parts, the parity-conserving $H_{W}^{PC}$ and the parity-violating $H_{W}^{PV}$~\cite{Niu:2020gjw,Wang:2022zja},
\begin{eqnarray}\label{Hww}
H_{W}=H_{W}^{PC}+H_{W}^{PV}.
\end{eqnarray}
With a nonrelativistic expansion, the two operators are approximately given by
\begin{eqnarray}\label{Hw}
H_{W}^{PC}&\simeq&a_1^{\rm eff}\frac{G_F}{\sqrt{2}}V_{cb}V_{45}^*  \frac{\hat{\phi}_c \hat{O}^f}{(2\pi)^3}\delta^3(\textbf{p}_3-\textbf{p}_3'-\textbf{p}_4-\textbf{p}_5) \Bigg \{\left(\vsig_3-\vsig_4\right) \cdot \left(\frac{\textbf{p}_3'}{2m_3'}+\frac{\textbf{p}_3}{2m_3}-\frac{\textbf{p}_5}{2m_5}-\frac{\textbf{p}_4}{2m_4}\right)\nonumber \\
&&
+i\vsig_4 \cdot \left[\vsig_3 \times \left(\frac{\textbf{p}_3}{2m_3}-\frac{\textbf{p}_3'}{2m_3'}\right)\right]
+i\vsig_3 \cdot \left[ \vsig_4
\times \left(\frac{\textbf{p}_4}{2m_4}-\frac{\textbf{p}_5}{2m_5}\right)\right] \Bigg \}\,,\nonumber\\
H_{W}^{PV}&\simeq&a_1^{\rm eff} \frac{G_F}{\sqrt{2}}V_{cb}V_{45}^*  \frac{\hat{\phi}_c  \hat{O}^f}{(2\pi)^3}(\vsig_3 \cdot \vsig_4 - 1)\delta^3(\textbf{p}_3-\textbf{p}_3'-\textbf{p}_4-\textbf{p}_5),
\end{eqnarray}
where, $\textbf{p}_j$, $m_j$, and $\vsig_j$ stand for the
momentum, mass, and spin operator of the $j$-th quark, respectively, as shown in
Fig.~\ref{tu}.  Here,  $\hat{\phi}_c $ and $\hat{O}_f$ stand for the color and flavor operators, respectively, which are
explicitly given by
\begin{eqnarray}\label{OP1}
\hat{O}^f  =  b_5^\dagger(q)b_4^\dagger(\bar{q})b_3^\dagger(c)b_3(b),~\hat{\phi}_c= \delta_{c_4c_5}\delta_{c_{3'}c_3},
\end{eqnarray}
with $\hat{b}^{\dag}$ and $\hat{b}$ the quark creation and annihilation operators, respectively, and the
$\delta_{c_{i}c_j}$ represents that the colors of two quarks, $c_i$ and $c_{j}$, should be conserved.

Within the quark model framework, the decay amplitude for the $\Xi_b \to  \Xi_c^{(*)}h^-$ is given by
\begin{eqnarray}\label{Hww}
\mathcal{M}^{J_i,J_f,J_{h}}_{M_{J_i},M_{J_f},M_{J_h}}(\Xi_b \to  \Xi_c^{(*)}h^-) =  \mathcal{M}^{J_i,J_f,J_{h},PC}_{M_{J_i},M_{J_f},M_{J_h}}+\mathcal{M}^{J_i,J_f,J_{h},PV}_{M_{J_i},M_{J_f},M_{J_h}},
\end{eqnarray}
with
\begin{eqnarray}\label{aaa}
\mathcal{M}^{J_i,J_f,J_{h},PC}_{M_{J_i},M_{J_f},M_{J_h}}&=&\left\langle \varPsi_{J_fM_{J_f}}^{\Xi_c^{(*)}} \varPsi_{J_hM_{J_h}}^{h} \left | H_{W}^{PC}\right |\varPsi_{J_iM_{J_i}}^{\Xi_b} \right\rangle,\\
\mathcal{M}^{J_i,J_f,J_{h},PV}_{M_{J_i},M_{J_f},M_{J_h}}&=&\left\langle \varPsi_{J_fM_{J_f}}^{\Xi_c^{(*)}} \varPsi_{J_hM_{J_h}}^{h} \left | H_{W}^{PV} \right |\varPsi_{J_iM_{J_i}}^{\Xi_b} \right\rangle\label{bbb},
\end{eqnarray}
where $\varPsi_{J_iM_{J_i}}^{\Xi_b}$, $\varPsi_{J_fM_{J_f}}^{\Xi_c^{(*)}}$, and $\varPsi_{J_hM_{J_h}}^{h}$ denote the wave functions of $\Xi_b$, $\Xi_c^{(*)}$, and emitting meson $h^-$, respectively.

The total wave function of a hadron consists of four components:
a color wave function $\zeta_c$, a flavor wave function $\phi_f$, a spin wave function $\chi$, and a spatial wave function $\psi$. The color wave functions for the meson and baryon systems should be a color singlet.
For the $\Xi^{(\ast)}_{Q}$ ($Q=c,b$) baryons, the light quarks in which satisfy the SU(3) symmetry,
their flavor wave function belong the $\bar{3}_F$ representation, i.e.,
\begin{equation}
\phi^{\Xi_Q}_f = \begin{cases}
        \frac{1}{\sqrt{2}}(us-su)Q,  &$for$~\Xi_{b(c)}^{0(+)}\\
        \frac{1}{\sqrt{2}}(ds-sd)Q,  &$for$~\Xi_{b(c)}^{-(0)}\\
        \end{cases}.
\end{equation}

For a singly heavy baryon $q_1q_2Q_3$, we define the relative momenta associated with the $\rho$ and $\lambda$ modes by
\begin{eqnarray}
\mathbf{p}_\rho&=&\frac{\sqrt{2}}{2}(\textbf{p}_1-\textbf{p}_2)\,,\nonumber\\
\mathbf{p}_\lambda&=&
\frac{\sqrt{6}}{2}\frac{m_3(\textbf{p}_1+\textbf{p}_2)-(m_1+m_2)\textbf{p}_3}{m_1+m_2+m_3}.
\end{eqnarray}
We adopt simple harmonic oscillator (SHO) spatial wave functions for the $\Xi_Q^{(\ast)}$ states. For a state with oscillator quantum number $N$ and orbital angular momentum $L$, the $\rho$ and $\lambda$ wave functions are coupled to form~\cite{Mitroy:2013eom,Varga:1997xga,Varga:1995dm,Zhong:2024mnt}
\begin{eqnarray}\label{Swf}
\psi_{NLM_L}(\textbf{p}_\rho,\textbf{p}_\lambda) = [R_{n_\rho l_\rho}(p_\rho)\mathcal{Y}_{l_{\rho}m_{\rho}}(\textbf{p}_\rho) \otimes R_{n_\lambda l_\lambda}(p_\lambda)\mathcal{Y}_{l_{\lambda} m_{\lambda}}(\textbf{p}_\lambda)]_{LM_L}^N,
\end{eqnarray}
where $n_{\rho/\lambda}$, $l_{\rho/\lambda}$, and $m_{\rho/\lambda}$ denote the principal, orbital, and magnetic quantum numbers of the $\rho/\lambda$ oscillators, respectively. The total oscillator and orbital quantum numbers satisfy $N=2(n_{\rho}+n_{\lambda})+l_{\rho}+l_{\lambda}$, $L=l_\rho+l_\lambda,...,|l_\rho-l_\lambda|$, and $M_L=m_\rho+m_\lambda$. In Eq.~(\ref{Swf}), $\mathcal{Y}_{lm}(\textbf{p})\equiv|\textbf{p}|^{l}Y_{lm}(\mathbf{\hat{p}})$ is the solid harmonic polynomial of degree $l$. The corresponding SHO radial function in momentum space is given by
\begin{eqnarray}\label{wf}
R_{nl}(p)= (i)^l(-1)^n\left[\frac{2n!}{(n+l+1/2)!}\right]^{1/2}\frac{1}{\beta^{l+3/2}} \mathrm{exp}\left(-\frac{\textbf{p}^2}{2\beta^2}\right)L_n^{l+1/2}(\textbf{p}^2/\beta^2).
\end{eqnarray}
The $\rho$ and $\lambda$ modes have separate oscillator parameters, $\beta_\rho$ and $\beta_\lambda$.

%%%%------------------------------------------------------------------------------------Tab-I
\begin{table*}[htbp]
\begin{center}
\caption{\label{Totalwavefunction} The total wave functions for the $\Xi_c$ baryons up to the $2D$ states. The Clebsch-Gordan series for the spin and orbital angular-momentum,
$|JM_J\rangle=\Sigma_{M_{L}+M_{S}=M_J} \langle LM_{L},SM_{S}|J M_J\rangle \ ^N\psi_{LM_L}\chi_{SM_S}$ is omitted. }
\begin{tabular}{lccccccccccccccccccccccccccccccccccccccccccccc}\hline\hline
State                                          ~~~~~~& $n_\rho$ ~~~~~~& $L_\rho$     ~~~~~~&  $n_\lambda$      ~~~~~~&  $L_\lambda$  ~~~~~~&  $N$  ~~~~~~&  $L$  ~~~~~~& $S$   ~~~~~~& $J^P$      ~~~~~~~~~~~~~~& Wave function     \\\hline
$|\Xi_c ~~1^2S J^P \rangle$                ~~~~~~& 0   ~~~~~~& 0   ~~~~~~&  0    ~~~~~~&  0   ~~~~~~&  0    ~~~~~~&  0    ~~~~~~& $\frac{1}{2}$                 ~~~~~~& $\frac{1}{2}^+$                     ~~~~~~~~~~~~~~&$^{0}\psi^{S}_{00} \chi^{\rho}_{S_z} \phi \zeta_B$ \\
$|\Xi_c ~~1^2P_{\lambda} J^P \rangle$      ~~~~~~& 0   ~~~~~~& 0   ~~~~~~&  0    ~~~~~~&  1   ~~~~~~&  1    ~~~~~~&  1    ~~~~~~& $\frac{1}{2}$                 ~~~~~~& $\frac{1}{2}^-$, $\frac{3}{2}^-$    ~~~~~~~~~~~~~~&$^{1}\psi^{\lambda}_{1M_L} \chi^{\rho}_{S_z} \phi \zeta_B$ \\
$|\Xi_c ~~2^2S_{\lambda} J^P \rangle$      ~~~~~~& 0   ~~~~~~& 0   ~~~~~~&  1    ~~~~~~&  0   ~~~~~~&  2    ~~~~~~&  0    ~~~~~~& $\frac{1}{2}$                 ~~~~~~& $\frac{1}{2}^+$                     ~~~~~~~~~~~~~~&$^{2}\psi^{\lambda}_{00} \chi^{\rho}_{S_z} \phi \zeta_B$ \\
$|\Xi_c ~~1^2D_{\lambda} J^P \rangle$      ~~~~~~& 0   ~~~~~~& 0   ~~~~~~&  0    ~~~~~~&  2   ~~~~~~&  2    ~~~~~~&  2    ~~~~~~& $\frac{1}{2}$                 ~~~~~~& $\frac{3}{2}^+$, $\frac{5}{2}^+$    ~~~~~~~~~~~~~~&$^{2}\psi^{\lambda}_{2M_L} \chi^{\rho}_{S_z} \phi \zeta_B$ \\
$|\Xi_c ~~2^2P_{\lambda} J^P \rangle$      ~~~~~~& 0   ~~~~~~& 0   ~~~~~~&  1    ~~~~~~&  1   ~~~~~~&  3    ~~~~~~&  1    ~~~~~~& $\frac{1}{2}$                 ~~~~~~& $\frac{1}{2}^-$, $\frac{3}{2}^-$    ~~~~~~~~~~~~~~&$^{3}\psi^{\lambda}_{1M_L} \chi^{\rho}_{S_z} \phi \zeta_B$ \\
$|\Xi_c ~~1^2F_{\lambda} J^P \rangle$      ~~~~~~& 0   ~~~~~~& 0   ~~~~~~&  0    ~~~~~~&  3   ~~~~~~&  3    ~~~~~~&  3    ~~~~~~& $\frac{1}{2}$                 ~~~~~~& $\frac{5}{2}^-$, $\frac{7}{2}^-$    ~~~~~~~~~~~~~~&$^{3}\psi^{\lambda}_{3M_L} \chi^{\rho}_{S_z} \phi \zeta_B$ \\
$|\Xi_c ~~3^2S_{\lambda} J^P \rangle$      ~~~~~~& 0   ~~~~~~& 0   ~~~~~~&  2    ~~~~~~&  0   ~~~~~~&  4    ~~~~~~&  0    ~~~~~~& $\frac{1}{2}$                 ~~~~~~& $\frac{1}{2}^+$                     ~~~~~~~~~~~~~~&$^{4}\psi^{\lambda}_{00} \chi^{\rho}_{S_z} \phi \zeta_B$ \\
$|\Xi_c ~~2^2D_{\lambda} J^P \rangle$      ~~~~~~& 0   ~~~~~~& 0   ~~~~~~&  1    ~~~~~~&  2   ~~~~~~&  4    ~~~~~~&  2    ~~~~~~& $\frac{1}{2}$                 ~~~~~~& $\frac{3}{2}^+$, $\frac{5}{2}^+$    ~~~~~~~~~~~~~~&$^{4}\psi^{\lambda}_{2M_L} \chi^{\rho}_{S_z} \phi \zeta_B$ \\
\hline\hline
\end{tabular}
\end{center}
\end{table*}
%%%%------------------------------------------------------------------------------------Tab-I

In the $L$-$S$ coupling scheme, the spatial and spin wave functions are coupled to total angular momentum $J$. The total $\Xi_Q^{(\ast)}$ baryon wave function is then given by~\cite{Zhong:2025oti}
\begin{eqnarray}
\varPsi_{JM_J}^{\Xi_{Q}^{(\ast)}} = \mathcal{A}\left \{ [\psi_{NLM_L}(\textbf{p}_\rho,\textbf{p}_\lambda) \otimes \chi^{\sigma}_{SM_S}]_{JM_J} \phi_{f}^{\Xi_Q} \zeta_{c} \right \},
\end{eqnarray}
where $M_J$ is the $z$-component of $J$, and $\mathcal{A}$ enforces antisymmetry under exchange of the two light quarks. Here, $S$ and $M_S$ denote the total spin and its $z$-component, respectively. The spin wave functions $\chi^{\sigma}_{SM_S}$ with permutation symmetries $\sigma(=s,\rho,\lambda)$ are given in Refs.~\cite{Xiao:2013xi,Wang:2017kfr}. The total wave functions of the $\Xi_c^{(\ast)}$ states up to $2D$ are listed in Table~\ref{Totalwavefunction}. The wave functions of the mesons $h^-=\pi^-,\rho^-,K^-,K^{*-},D^-,D^{*-},D_s^-,D_s^{*-}$ are described in Ref.~\cite{Wang:2025pcs}.

Utilizing  the decay amplitudes worked out in the constituent quark model,
the partial decay width and asymmetry parameter $\alpha$ for the $\Xi_b \to  \Xi_c^{(*)}h^-$ process are calculated by
\begin{eqnarray}\label{dww}
\Gamma &=& 8\pi^2\frac{|\textbf{q}|E_{h}E_{\Xi_c^{(*)}}}{M_{\Xi_b}}\frac{1}{2J_{\Xi_b}+1} \sum_{M_{J_i}=M_{J_f}+M_{J_h}}|\mathcal{M}^{J_i,J_f,J_{h}}_{M_{J_i},M_{J_f},M_{J_h}}|^2,\\
\alpha &=&
\frac{
2\sum_{M_{J_i}=M_{J_f}+M_{J_h}}\mathrm{Re}\left[
\left(\mathcal{M}^{J_i,J_f,J_{h},PV}_{M_{J_i},M_{J_f},M_{J_h}}\right)^*
\mathcal{M}^{J_i,J_f,J_{h},PC}_{M_{J_i},M_{J_f},M_{J_h}}
\right]}{\sum_{M_{J_i}=M_{J_f}+M_{J_h}}\left(\left|\mathcal{M}^{J_i,J_f,J_{h},PV}_{M_{J_i},M_{J_f},M_{J_h}}\right|^{2}
+
\left|\mathcal{M}^{J_i,J_f,J_{h},PC}_{M_{J_i},M_{J_f},M_{J_h}}\right|^{2}\right)}.
\end{eqnarray}
where $\textbf{q}$ and $E_{h}$ is the three-momentum and energy of the meson $h$, respectively,
$E_{\Xi_c^{(*)}}$ is the energy of the $\Xi_c^{(*)}$ baryon,
and $M_{\Xi_b}$ is the mass of the $\Xi_b$ baryon.

\subsection{Parameters}

In the numerical calculations, the Cabibbo-Kobayashi-Maskawa matrix elements and the lifetimes of the $\Xi_b^0$ and $\Xi_b^-$ baryons are taken from the Particle Data Group~\cite{pdg}.  Their values used in this work are
\begin{eqnarray}
(V_{ud},V_{us}) &=& (0.9737,0.2243), \\  %\nonumber
(V_{cd},V_{cs},V_{cb}) &=& (0.225,0.969,0.041),\\
(\tau_{\Xi_b^0},\tau_{\Xi_b^-}) &=& (1.472,1.570)\times10^{-12}~{\rm s}.
%\nonumber
\end{eqnarray}
The Fermi constant is taken to be
$G_F=1.1663787\times10^{-5}~\mathrm{GeV}^{-2}$~\cite{pdg}. For the Wilson coefficients, we adopt $(c_1^{\mathrm{eff}},c_2^{\mathrm{eff}})=(1.1,-0.25)$, following Refs.~\cite{Gutsche:2018utw,Buchalla:1995vs,Altmannshofer:2008dz}.
Within the framework of generalized factorization, we take
$N_c^{\rm eff}=3$ to obtain the central value for $a_1^{\mathrm{eff}}$,
and let $N_c^{\rm eff}$ vary in the range of $(2,\infty)$ to estimate
the uncertainties associated with nonfactorizable QCD effects.
This leads to
\begin{eqnarray}\label{a1}
a_1^{\mathrm{eff}}=1.02^{+0.08}_{-0.04}\,.
\end{eqnarray}

For the quark-model inputs, the constituent quark masses are taken as
\begin{equation}
m_{u/d}=450~{\rm MeV},\qquad
m_s=550~{\rm MeV},\qquad
m_c=1450~{\rm MeV},\qquad
m_b=4800~{\rm MeV},
\end{equation}
which are consistent with those employed in recent potential-model studies of the heavy-light meson spectra~\cite{Ni:2023lvx}.

The spatial wave functions of the mesons and baryons are described using SHO parameters. Following Ref.~\cite{Zhong:2008kd}, the quark-mass dependent SHO parameter $\beta$ for a final-state meson composed of $q\bar q$ is given by
\begin{equation}\label{beta_mes}
\beta=
\left[
\frac{2m_qm_{\bar q}}
{(m_q+m_{\bar q})m_u}
\right]^{1/2}\beta_0,
\end{equation}
where $m_q$ and $m_{\bar q}$ are the constituent masses
of the quark and antiquark, respectively. The reference parameter $\beta_0$ is fixed at $400\pm40$ MeV, which also specifies the wave functions of the $\pi^-$ and $\rho^-$ mesons.

For the $\Xi_b$ and $\Xi_c^{(*)}$ baryons, the $\rho$-mode SHO parameter is obtained from the same prescription,
\begin{equation}\label{alpha_rho}
\beta_\rho=
\left[
\frac{2m_um_s}
{(m_u+m_s)m_u}
\right]^{1/2}\beta_0.
\end{equation}
The $\lambda$-mode SHO parameter can be related to that of the $\rho$ mode by~\cite{Wang:2017kfr,Yao:2018jmc}
\begin{equation}\label{alpha_lambda}
\beta_{\lambda}=
\left(
\frac{3m_{b(c)}}
{m_u+m_s+m_{b(c)}}
\right)^{1/4}\beta_{\rho},
\end{equation}
where $m_{b(c)}$ represents the heavy-quark mass in the $\Xi_{b(c)}$ baryon.

The masses of the experimentally established baryons, $\Xi_b^0$ and $\Xi_c^{(*)+}$, and those of the final-state mesons, $\pi^-$, $\rho^-$, $K^-$, $K^{*-}$, $D^-$, $D^{*-}$, $D_s^-$, and $D_s^{*-}$, are taken from the Particle Data Group~\cite{pdg}. For the $\Xi_c^*$ states that have not yet been experimentally established, we employ the masses predicted within the relativistic quark model of Ref.~\cite{Ebert:2011kk}. All numerical inputs relevant to the present calculations are summarized in Tables~\ref{a1}.

\begin{table}[htp]
\begin{center}
\caption{\label{a1} The masses (MeV) for the observed baryons and mesons taken from the PDG~\cite{pdg}. }
\begin{tabular}{cccccccccccccccccccccccccc}\hline\hline
State     ~~~&$\Xi_b^0$  ~~~&$\Xi_b^-$   ~~~&$\pi^-$  ~~~&$K^-$  ~~~&$D^-$   ~~~&$D_s^-$  ~~~&$\rho^-$   ~~~&$K^{\ast-}$   ~~~&$D^{\ast-}$   ~~~&$D_s^{\ast-}$ \\
Mass ~~~&5792    ~~~&5797     ~~~&140      ~~~&494     ~~~&1870     ~~~&1968     ~~~&775      ~~~&896      ~~~&2007     ~~~&2112      \\
\hline\hline
State     ~~~&$\Xi_c^+$  ~~~&$\Xi_c^0$ ~~~&$\Xi_c(2645)^+$  ~~~&$\Xi_c(2645)^0$  ~~~&$\Xi_c(2790)^+$  ~~~&$\Xi_c(2790)^0$   ~~~&$\Xi_c(2815)^+$  ~~~&$\Xi_c(2815)^0$ ~~~&$\Xi_c(2970)^+$       \\
Mass ~~~&2468   ~~~&2471  ~~~&2645  ~~~&2646  ~~~&2792  ~~~&2794  ~~~&2817  ~~~&2820    ~~~&2965            \\\hline\hline
State ~~~&$\Xi_c(2970)^0$  ~~~&$\Xi_c(3055)^+$ ~~~&$\Xi_c(3055)^0$ ~~~&$\Xi_c(3080)^+$ ~~~&$\Xi_c(3080)^0$   ~~~&$\Xi_c(3123)^+$\\
Mass ~~~&2966 ~~~&3055    ~~~&3061  ~~~&3077  ~~~&3080   ~~~&3123 \\\hline\hline
\end{tabular}
\end{center}
\end{table}

It should be pointed out that there are some uncertainties in our predictions arising from the model parameters. Our analysis indicates that these uncertainties originate mainly from the SHO parameters, as well as the effective coefficient $a_1^{\mathrm{eff}}$ adopted in the numerical calculations. Typically, the SHO parameters carry an uncertainty of $\sim 10\%$. Taking a $10\%$ variation in the the parameters $\beta_{\rho}$ and $\beta$, together with the uncertainty in $a_1^{\mathrm{eff}}=1.02^{+0.08}_{-0.04}$, we estimate the uncertainties of our predictions, which are collected in Tabs.~\ref{result1}--\ref{result3}. One can find that the uncertainties in the branching fractions arising from the SHO parameters could reach up to $\sim 50\%$. The uncertainty in $a_1$ introduces an additional uncertainty of approximately $^{+16\%}_{-8\%}$ in the predicted branching fractions. In constrast, the asymmetry parameter $\alpha$ depends only weakly on the SHO parameters and is independent of $a_1^{\mathrm{eff}}$; we therefore neglect its associated
uncertainty. The results for the asymmetry parameter $\alpha$ in the $\Xi_b\to\Xi_c^{(*)}h^-$ decays are listed in Tabs.~\ref{result4}--\ref{result6}.

%%%%==============================================================================================%%%%

\section{Numerical results and discussion}\label{DISSCUS}

\subsection{$\Xi_b \rightarrow \Xi_c (1S) h^-$}

In 2016, the LHCb Collaboration observed the decay
$\Xi_b^- \to \Xi_c^0\pi^-$, with the $\Xi_c^0$ reconstructed through the
$\Xi_c^0 \to pK^-K^-\pi^-$ channel~\cite{LHCb:2016coe}.
More recently, the $\Xi_b^0 \to \Xi_c^+ D_s^-$ and
$\Xi_b^- \to \Xi_c^0 D_s^-$ decay modes have been also observed
for the first time by the LHCb Collaboration~\cite{LHCb:2023Ds}.
Despite this experimental progress, their absolute branching fractions
remain unmeasured.
We obtain the branching fractions
$\mathcal{B}[\Xi_b^-\to \Xi_c^0\pi^-/\Xi_c^0D_s^-]
\simeq(4.99/8.66)\times 10^{-3}$
and
$\mathcal{B}(\Xi_b^0 \to \Xi_c^+ D_s^-)\simeq 8.11\times 10^{-3}$.
Furthermore, we obtain the  the branching fraction ratio
\begin{eqnarray}
R_{\Xi_b^0/\Xi_b^-}
\equiv
\frac{\mathcal{B}(\Xi_b^0 \to \Xi_c^+ D_s^-)}
{\mathcal{B}(\Xi_b^- \to \Xi_c^0 D_s^-)}
\simeq 93.6\%,
\end{eqnarray}
which is in good agreement with the experimentally measured ratio
$R_{\Xi_b^0/\Xi_b^-}^{exp}
\equiv
\frac{\sigma(\Xi_b^0)}{\sigma(\Xi_b^-)}
\frac{\mathcal{B}(\Xi_b^0 \to \Xi_c^+ D_s^-)}
{\mathcal{B}(\Xi_b^- \to \Xi_c^0 D_s^-)}
=(93.6\pm9.6\pm6.1\pm51.0)\%$,
assuming that the production cross sections of $\Xi_b^0$ and $\Xi_b^-$
are approximately equal~\cite{LHCb:2023Ds}.

In addition, we obtain the branching fractions
$\mathcal{B}[\Xi_b^-\rightarrow \Xi_c^0
(K^-, K^{\ast-}, D^-, D^{\ast-}, D_s^{\ast-})]
\simeq(0.27,\,0.34,\,
0.43,\,
0.82,\,15.8)\times 10^{-3}$ and $\mathcal{B}[\Xi_b^0\rightarrow \Xi_c^+
(K^-, K^{\ast-}, D^-, D^{\ast-}, D_s^{\ast-})]
= (0.26,\,0.32,\,0.41,\,
0.77,\,14.9)\times 10^{-3}$.
As shown in Table \ref{result1}, our results are in good agreement with those obtained within
the covariant confined quark model (CCQM)~\cite{Gutsche:2018utw,Patel:2026skc},
the light-front quark model (LFQM)~\cite{Chua:2019yqh,Li:2021kfb,Zhao:2018zcb},
and the relativistic three-quark model (RQM)~\cite{Ivanov:1997ra,Ivanov:1997hi}.
It is worth noting that the central values of our predicted branching fractions
$\mathcal{B}(\Xi_b^- \rightarrow \Xi_c^0 \rho^-)
\simeq 6.13 \times 10^{-3}$
and $\mathcal{B}(\Xi_b^0 \rightarrow \Xi_c^+ \rho^-)
\simeq 5.74 \times 10^{-3}$
are approximately a factor of two smaller than those predicted with the LFQM in Refs.~\cite{Chua:2019yqh,Li:2021kfb}.
It should be mentioned that the difference of the predictions from the LFQM and our quark model also occurs in the $\Lambda_b \to \Lambda_c\rho^-$ decay~\cite{Wang:2025pcs}.
%Interestingly, a similar pattern is found for the
%$\Lambda_b \to \Lambda_c\rho^-$ decay, where our quark model prediction
%for the branching fraction is about a factor of $2-3$ smaller than
%that obtained within the LFQM~\cite{Wang:2025pcs}.

Furthermore, we calculate the asymmetry
parameters for the $\Xi_b\to\Xi_c(1S)h^-$ decays. Our results together with other model predictions are listed in Table~\ref{result4}.
Our predictions for the $D^-$ and $D_s^-$ emission modes are close to the LFQM results.
For the other decay modes, however, our predicted asymmetry parameters are a factor of $\sim2$ smaller than the LFQM predictions.
To better understand the behavior of $\alpha$ in our quark model,
we give some discussions for the $\Xi_b^0 \to \Xi_c^+(\pi^-,K^-,D^-,D_s^-)$ processes.
From the amplitudes obtained from Eqs.~(\ref{aaa})--(\ref{bbb}), the asymmetry parameters for these processes are extracted as
\begin{eqnarray}\label{alpha1}
\alpha=\frac{-4\mathcal{K}_m}{4+|\mathcal{K}_m|^2},
\end{eqnarray}
with
\begin{eqnarray}\label{Km}
\mathcal{K}_m&=&\frac{|\textbf{q}|}{(m_1+ m_2+m_{3'})} \Bigg[ \frac{\beta_{\lambda_f}^2}{\beta_{\lambda_f}^2+\beta_{\lambda_i}^2}\frac{2(m_1+m_2) }{m_3'}-\frac{\beta_{\lambda_i}^2}{\beta_{\lambda_f}^2+\beta_{\lambda_i}^2} \frac{2(m_1+m_2)}{m_3}+\left(2+\frac{m_1+m_2+m_{3'}}{m_5}\right)+\left(\frac{m_1+m_2+m_{3'}}{m_4}\right)\Bigg].
\end{eqnarray}
It is seen that asymmetry parameters obviously depend on the constituent masses. According to definitions as shown Fig.~\ref{tu}, the $m_1$, $m_2$, $m_5$ are constituent masses for light quarks, $m_{3}$ and $m_{3'}$ are constituent masses for heavy $b$ and $c$ quarks, respectively.
For the light $\pi^-$ and $K^-$ emitting processes, $m_{4}$ is constituent mass of light quarks, the last term $\frac{m_1+m_2+m_{3'}}{m_4}$ in Eq.~(\ref{Km}) has a significant effect on the asymmetry parameter, which leads to a small value. While for the $D^-$ and $D_s^-$ emitting processes, the $\frac{m_1+m_2+m_{3'}}{m_4}$ term is strongly suppressed by the heavy $c$ quark mass $m_{4}$, thus, we obtain a relatively large asymmetry parameter.

\begin{table*}[htbp]
\begin{center}
\caption{\label{result1}  Branching fractions (in units of $10^{-3}$) for the $\Xi_b\rightarrow \Xi_c h^-$ processes ($h^-=\pi^-$, $\rho^-$, $K^-$, $K^{*-}$, $D^-$, $D^{*-}$, $D_s^-$, $D_s^{*-}$). The first error of our predictions comes from $a_1$ in Eq.~(\ref{a1}), and the second from the harmonic-oscillator parameters
$\beta$ and $\beta_{\rho}$ in Eqs.~(\ref{beta_mes}) and ~(\ref{alpha_rho}).}
\begin{tabular}{lccccccccccccccccccccccccccccccccccccccccccccc}\hline\hline
Decay modes    &$\mathcal{B}$(our)    &LFQM~\cite{Chua:2019yqh}
          &LFQM~\cite{Li:2021kfb}
          &CCQM~\cite{Patel:2026skc}
          &LFQ~\cite{Zhao:2018zcb}
          &NQM~\cite{Cheng:1996cs}
          &RQM~\cite{Ivanov:1997ra,Ivanov:1997hi}
          &CCQM~\cite{Gutsche:2018utw}    \\ \hline

$\Xi_b^0 \rightarrow \Xi_c^+ \pi^-$                       &$4.67^{+0.80+3.24}_{-0.37-2.55}$
          & $ 3.66_{-1.59}^{+2.29} $
          & $4.04$
          & $4.02(4.27)$
          & $8.37$
          & $4.9$
          & $7.08$
          &       \\
$\Xi_b^0 \rightarrow \Xi_c^+ K^-$                        &$0.26^{+0.04+0.17}_{-0.02-0.14}$
         &$ 0.31_{-0.13}^{+0.18} $
         &$0.31$
         &$0.30(0.32)$
         &$0.667$              \\
$\Xi_b^0 \rightarrow \Xi_c^+ D^-$
&$0.41^{+0.07+0.20}_{-0.03-0.17}$
          & $ 0.43_{-0.20}^{+0.29} $
          & $0.58$
          & $0.46(0.53)$
          & $0.949$
         &&
          & $0.45$       \\
$\Xi_b^0 \rightarrow \Xi_c^+ D_s^-$
&$8.11^{+1.38+3.85}_{-0.65-3.44}$
          & $ 10.87_{-5.03}^{+7.51} $
          & $14.8$
          & 10.5(11.2)
          & $24.6$
          &% $14.6$
          &&       \\
$\Xi_b^0 \rightarrow \Xi_c^+ \rho^-$
&$5.74^{+0.98+3.76}_{-0.46-3.03}$
          &$ 10.88_{-4.74}^{+6.83} $
          &$13.3$
          &$11.2$
          &$24.0$            \\
$\Xi_b^0 \rightarrow \Xi_c^+ K^{\ast-}$
&$0.32^{+0.05+0.21}_{-0.03-0.17}$
          &$ 0.56_{-0.24}^{+0.35} $
          &$0.71$
          &$0.49$
          &$1.23$               \\
$\Xi_b^0 \rightarrow \Xi_c^+ D^{\ast-}$
&$0.77^{+0.13+0.36}_{-0.06-0.32}$
          & $ 0.77_{-0.35}^{+0.50} $
          &$1.51$
          &$1.03$
          &$1.54$
          &
          &
          & $0.95$       \\
$\Xi_b^0 \rightarrow \Xi_c^+ D_s^{\ast-}$
&$14.86^{+2.54+6.03}_{-1.19-6.69}$
          & $ 16.24_{-7.25}^{+10.54} $
          & $32.4$
          & $30.1$
          & $36.5$
          &% $23.1$
          &
          &        \\

$\Xi_b^- \rightarrow \Xi_c^0 \pi^-$
&$4.99^{+0.85+3.46}_{-0.40-2.72}$
          & $ 3.88_{-1.69}^{+2.43} $
          & $4.29$
          & $4.27$
          & $8.93$
          & $5.2$
          & 10.13
          &       \\
$\Xi_b^- \rightarrow \Xi_c^0 K^-$
&$0.27^{+0.05+0.19}_{-0.02-0.15}$
          &$ 0.29_{-0.13}^{+0.18} $
          &$0.33$
          &$0.32$
          &$0.711$             \\
$\Xi_b^- \rightarrow \Xi_c^0 D^-$
&$0.43^{+0.07+0.21}_{-0.03-0.19}$
          &$ 0.45_{-0.21}^{+0.31} $
          &$0.62$
          &$0.53$
          &$1.01$          \\
$\Xi_b^- \rightarrow \Xi_c^0 D_s^-$
&$8.66^{+1.48+4.10}_{-0.69-3.67}$
          &$ 11.54_{-5.34}^{+7.98} $
          &$15.7$
          &$11.2$
          &$26.2$              \\
$\Xi_b^- \rightarrow \Xi_c^0 \rho^-$
&$6.13^{+1.05+4.01}_{-0.49-3.24}$
          &$ 11.56_{-5.04}^{+7.25} $
          &$14.1$
          &$12.5$
          &$25.6$           \\
$\Xi_b^- \rightarrow \Xi_c^0 K^{\ast-}$
&$0.34^{+0.06+0.22}_{-0.03-0.18}$
          &$ 0.60_{-0.26}^{+0.37} $
          &$0.76$
          &$0.56$
          &$1.31$              \\
$\Xi_b^- \rightarrow \Xi_c^0 D^{\ast-}$
&$0.82^{+0.14+0.38}_{-0.07-0.34}$
          &$ 0.83_{-0.37}^{+0.53} $
          &$1.60$
          &$1.07$
          &$1.64$             \\
$\Xi_b^- \rightarrow \Xi_c^0 D_s^{\ast-}$
&$15.80^{+2.70+7.12}_{-1.27-6.42}$
          &$ 17.26_{-7.70}^{+11.2} $
          &$34.4$
          &$32.1$
          &$39.0$              \\
\hline\hline
\end{tabular}
\end{center}
\end{table*}

\begin{table*}[htbp]
\caption{Branching fractions for the
$\Xi_b^0 \rightarrow \Xi_c^{(*)+} h^-$ processes
($h^-=\pi^-$, $\rho^-$, $K^-$, $K^{*-}$,
$D^-$, $D^{*-}$, $D_s^-$, $D_s^{*-}$).
The first error of our predictions comes from
$a_1$ in Eq.~(\ref{a1}),
the second one comes from
the harmonic-oscillator parameters $\beta$ and $\beta_\rho$
in Eqs.~(\ref{beta_mes}) and~(\ref{alpha_rho}).
$M_f$ stands for the mass of the final state
$\Xi_c^{(*)}$.}
\label{result2}

\centering
\renewcommand{\arraystretch}{1.2}
\setlength{\tabcolsep}{5pt}

\begin{tabular*}{\textwidth}
{@{\extracolsep{\fill}}lccccc@{}}
\hline\hline
State & $M_f$ (MeV)
& $10^{3}\mathcal{B}_{\pi^-}$
& $10^{3}\mathcal{B}_{\rho^-}$
& $10^{4}\mathcal{B}_{K^-}$
& $10^{4}\mathcal{B}_{K^{*-}}$\\
\hline

$|\Xi_c ~1^2P_{\lambda} \frac{1}{2}^- \rangle$
& 2792
& $4.58^{+0.78+2.04}_{-0.37-1.92}$
& $5.18^{+0.88+2.18}_{-0.42-2.06}$
& $2.49^{+0.42+1.09}_{-0.20-1.03}$
& $2.86^{+0.49+1.19}_{-0.23-1.12}$\\

$|\Xi_c ~1^2P_{\lambda} \frac{3}{2}^- \rangle$
& 2817
& $7.81^{+1.33+3.24}_{-0.63-3.13}$
& $8.04^{+1.37+3.20}_{-0.65-3.07}$
& $4.18^{+0.71+1.70}_{-0.34-1.64}$
& $4.30^{+0.73+1.68}_{-0.34-1.61}$\\

$|\Xi_c ~2^2S_{\lambda} \frac{1}{2}^+ \rangle$
& 2965
& $5.46^{+0.93+1.85}_{-0.44-1.69}$
& $5.10^{+0.87+1.70}_{-0.41-1.50}$
& $2.87^{+0.49+0.97}_{-0.23-0.87}$
& $2.68^{+0.46+0.89}_{-0.21-0.78}$\\

$|\Xi_c ~1^2D_{\lambda\lambda} \frac{3}{2}^+ \rangle$
& 3055
& $3.91^{+0.67+1.31}_{-0.31-1.16}$
& $4.01^{+0.68+1.33}_{-0.32-1.14}$
& $2.07^{+0.35+0.69}_{-0.17-0.61}$
& $2.16^{+0.37+0.72}_{-0.17-0.61}$\\

$|\Xi_c ~1^2D_{\lambda\lambda} \frac{5}{2}^+ \rangle$
& 3077
& $4.34^{+0.74+1.21}_{-0.35-1.44}$
& $4.63^{+0.79+1.27}_{-0.37-1.54}$
& $2.23^{+0.38+0.62}_{-0.18-0.74}$
& $2.43^{+0.41+0.66}_{-0.20-0.81}$\\

$|\Xi_c ~2^2P_{\lambda} \frac{1}{2}^- \rangle$
& 3179~\cite{Ebert:2011kk}
& $2.43^{+0.42+0.67}_{-0.20-0.84}$
& $2.33^{+0.40+0.66}_{-0.19-0.82}$
& $1.25^{+0.21+0.35}_{-0.10-0.43}$
& $1.22^{+0.21+0.35}_{-0.10-0.43}$\\

$|\Xi_c ~2^2P_{\lambda} \frac{3}{2}^- \rangle$
& 3201~\cite{Ebert:2011kk}
& $3.97^{+0.68+1.12}_{-0.32-1.41}$
& $3.88^{+0.66+1.15}_{-0.31-1.40}$
& $2.00^{+0.34+0.58}_{-0.16-0.71}$
& $2.00^{+0.34+0.60}_{-0.16-0.73}$\\

$|\Xi_c ~1^2F_{\lambda} \frac{5}{2}^- \rangle$
& 3278~\cite{Ebert:2011kk}
& $1.09^{+0.19+0.35}_{-0.09-0.42}$
& $1.01^{+0.17+0.34}_{-0.08-0.39}$
& $0.55^{+0.09+0.18}_{-0.04-0.21}$
& $0.51^{+0.09+0.18}_{-0.04-0.20}$\\

$|\Xi_c ~1^2F_{\lambda} \frac{7}{2}^- \rangle$
& 3292~\cite{Ebert:2011kk}
& $1.43^{+0.24+0.46}_{-0.11-0.54}$
& $1.31^{+0.22+0.45}_{-0.11-0.51}$
& $0.71^{+0.12+0.23}_{-0.06-0.27}$
& $0.67^{+0.11+0.24}_{-0.05-0.26}$\\

$|\Xi_c ~3^2S_{\lambda} \frac{1}{2}^+ \rangle$
& 3323~\cite{Ebert:2011kk}
& $1.20^{+0.21+0.45}_{-0.10-0.48}$
& $0.91^{+0.16+0.37}_{-0.07-0.37}$
& $0.59^{+0.10+0.23}_{-0.05-0.24}$
& $0.45^{+0.08+0.18}_{-0.04-0.18}$\\

$|\Xi_c ~2^2D_{\lambda\lambda} \frac{3}{2}^+ \rangle$
& 3388~\cite{Ebert:2011kk}
& $1.15^{+0.20+0.45}_{-0.09-0.47}$
& $0.96^{+0.16+0.41}_{-0.08-0.40}$
& $0.57^{+0.10+0.23}_{-0.05-0.23}$
& $0.49^{+0.08+0.21}_{-0.04-0.20}$\\

$|\Xi_c ~2^2D_{\lambda\lambda} \frac{5}{2}^+ \rangle$
& 3407~\cite{Ebert:2011kk}
& $1.20^{+0.21+0.55}_{-0.10-0.52}$
& $1.04^{+0.18+0.50}_{-0.08-0.46}$
& $0.57^{+0.10+0.27}_{-0.05-0.25}$
& $0.51^{+0.09+0.25}_{-0.04-0.23}$\\

\hline\hline

State & $M_f$ (MeV)
& $10^{4}\mathcal{B}_{D^-}$
& $10^{4}\mathcal{B}_{D^{*-}}$
& $10^{3}\mathcal{B}_{D_s^-}$
& $10^{3}\mathcal{B}_{D_s^{*-}}$\\
\hline

$|\Xi_c ~1^2P_{\lambda} \frac{1}{2}^- \rangle$
& 2792
& $2.51^{+0.43+0.88}_{-0.20-0.79}$
& $4.12^{+0.70+1.41}_{-0.33-1.24}$
& $4.83^{+0.82+1.68}_{-0.39-1.48}$
& $7.48^{+1.28+2.54}_{-0.60-2.20}$\\

$|\Xi_c ~1^2P_{\lambda} \frac{3}{2}^- \rangle$
& 2817
& $3.64^{+0.62+1.22}_{-0.29-1.06}$
& $3.46^{+0.59+1.15}_{-0.28-0.98}$
& $6.77^{+1.16+2.25}_{-0.54-1.92}$
& $6.39^{+1.09+2.12}_{-0.51-1.78}$\\

$|\Xi_c ~2^2S_{\lambda} \frac{1}{2}^+ \rangle$
& 2965
& $1.59^{+0.27+0.44}_{-0.13-0.54}$
& $1.28^{+0.22+0.36}_{-0.10-0.44}$
& $2.79^{+0.48+0.77}_{-0.22-0.95}$
& $2.18^{+0.37+0.62}_{-0.17-0.75}$\\

$|\Xi_c ~1^2D_{\lambda\lambda} \frac{3}{2}^+ \rangle$
& 3055
& $1.02^{+0.17+0.29}_{-0.08-0.35}$
& $1.32^{+0.23+0.38}_{-0.11-0.46}$
& $1.77^{+0.30+0.50}_{-0.14-0.60}$
& $2.10^{+0.36+0.62}_{-0.17-0.73}$\\

$|\Xi_c ~1^2D_{\lambda\lambda} \frac{5}{2}^+ \rangle$
& 3077
& $0.81^{+0.14+0.27}_{-0.07-0.31}$
& $1.06^{+0.18+0.37}_{-0.08-0.41}$
& $1.31^{+0.22+0.46}_{-0.11-0.50}$
& $1.54^{+0.26+0.57}_{-0.12-0.60}$\\

$|\Xi_c ~2^2P_{\lambda} \frac{1}{2}^- \rangle$
& 3179~\cite{Ebert:2011kk}
& $0.34^{+0.06+0.12}_{-0.03-0.13}$
& $0.38^{+0.06+0.14}_{-0.03-0.14}$
& $0.54^{+0.09+0.19}_{-0.04-0.20}$
& $0.53^{+0.09+0.19}_{-0.04-0.20}$\\

$|\Xi_c ~2^2P_{\lambda} \frac{3}{2}^- \rangle$
& 3201~\cite{Ebert:2011kk}
& $0.44^{+0.07+0.18}_{-0.03-0.17}$
& $0.47^{+0.08+0.20}_{-0.04-0.19}$
& $0.65^{+0.11+0.27}_{-0.05-0.26}$
& $0.62^{+0.11+0.27}_{-0.05-0.25}$\\

$|\Xi_c ~1^2F_{\lambda} \frac{5}{2}^- \rangle$
& 3278~\cite{Ebert:2011kk}
& $0.073^{+0.013+0.038}_{-0.006-0.032}$
& $0.063^{+0.011+0.035}_{-0.005-0.029}$
& $0.098^{+0.017+0.052}_{-0.008-0.043}$
& $0.069^{+0.012+0.039}_{-0.006-0.031}$\\

$|\Xi_c ~1^2F_{\lambda} \frac{7}{2}^- \rangle$
& 3292~\cite{Ebert:2011kk}
& $0.092^{+0.016+0.047}_{-0.007-0.041}$
& $0.077^{+0.013+0.043}_{-0.006-0.035}$
& $0.120^{+0.021+0.065}_{-0.010-0.054}$
& $0.083^{+0.014+0.047}_{-0.007-0.038}$\\

$|\Xi_c ~3^2S_{\lambda} \frac{1}{2}^+ \rangle$
& 3323~\cite{Ebert:2011kk}
& $0.066^{+0.011+0.033}_{-0.005-0.028}$
& $0.033^{+0.006+0.016}_{-0.003-0.014}$
& $0.088^{+0.015+0.043}_{-0.007-0.037}$
& $0.038^{+0.007+0.018}_{-0.003-0.016}$\\

$|\Xi_c ~2^2D_{\lambda\lambda} \frac{3}{2}^+ \rangle$
& 3388~\cite{Ebert:2011kk}
& $0.049^{+0.008+0.024}_{-0.004-0.021}$
& $0.035^{+0.006+0.017}_{-0.003-0.015}$
& $0.061^{+0.010+0.030}_{-0.005-0.026}$
& $0.034^{+0.006+0.016}_{-0.003-0.014}$\\

$|\Xi_c ~2^2D_{\lambda\lambda} \frac{5}{2}^+ \rangle$
& 3407~\cite{Ebert:2011kk}
& $0.031^{+0.005+0.021}_{-0.002-0.015}$
& $0.020^{+0.003+0.013}_{-0.002-0.010}$
& $0.034^{+0.006+0.023}_{-0.003-0.016}$
& $0.017^{+0.003+0.011}_{-0.001-0.008}$\\

\hline\hline
\end{tabular*}
\end{table*}

\subsection{$\Xi_b \rightarrow \Xi_c (1P,1D) h^-$}

According to the quark-model classification of the $\Xi_c$ baryons, there are two flavor-antisymmetric $\lambda$-mode $1P$-wave excited states,
$|\Xi_c~1^2P_\lambda\frac{1}{2}^-\rangle$ and
$|\Xi_c~1^2P_\lambda\frac{3}{2}^-\rangle$, which correspond to
the $\Xi_c(2790)$ and $\Xi_c(2815)$ resonances observed in experiments, respectively.
We calculate the branching fractions for the decays $\Xi_b^{0(-)}\rightarrow \Xi_c^{+(0)}(2790,2815)h^-$ (with $h^-=\pi^-,\rho^-,K^-,K^{*-},D^-,D^{*-},D_s^{-},D_s^{*-}$),
with our numerical results summarized in Tables~\ref{result2}--\ref{result3}.
Our predicted branching fractions of $\Xi_b^{0(-)}\to \Xi_c^{+(0)}(2790,2815)(\pi^-,\rho^-,D_s^-,D_s^{\ast-})$ are of the order of $10^{-3}$, which are consistent with the LFQM predictions~\cite{Chua:2019yqh,Li:2021kfb}.
Combining the branching fractions
$\mathcal{B}(\Xi_c(2790)^{+(0)} \to \Xi_c^{\prime 0(+)}\pi^{+(-)})\simeq 65\%$
and
$\mathcal{B}(\Xi_c(2815)^{+(0)} \to \Xi_c^{+(0)}\pi^-\pi^+)\simeq 35\%$ predicted in theory~\cite{Ponkhuha:2024gms},
we have
\begin{align}
\mathcal{B}\big[\Xi_b^{0(-)}\to \Xi_c^{+(0)}(2790)(\pi^-,\rho^-,D_s^-,D_s^{\ast-})\big]
\mathcal{B}\big[\Xi_c(2790)^{+(0)}\to \Xi_c^{\prime 0(+)}\pi^{+(-)}\big]\simeq(2.98,\,3.37,\,3.13,\,4.86)\times10^{-3},\\
\mathcal{B}\big[\Xi_b^{0(-)}\to \Xi_c^{+(0)}(2815)(\pi^-,\rho^-,D_s^-,D_s^{\ast-})\big]
\mathcal{B}\big[\Xi_c(2815)^{+(0)}\to \Xi_c^{+(0)}\pi^-\pi^+\big]\simeq(2.73,\,2.81,\,2.37,\,2.24)\times10^{-3}.
\end{align}
These sizable product branching fractions indicate that the $\Xi_c(2790)$ and $\Xi_c(2815)$ are most likely to be observed
via the above decay chains.
We further predict the following ratio
\begin{eqnarray}
\frac{\mathcal{B}(\Xi_b^{0(-)} \to \Xi_c^{+(0)}(2790) D_s^-)}
{\mathcal{B}(\Xi_b^{0(-)} \to \Xi_c^{+(0)}(2815) D_s^-)}
\simeq 0.71.
\end{eqnarray}
Experimental measurements of this ratio may provide an important test of the nature of $\Xi_c(2790)$ and $\Xi_c(2815)$.
%Further experimental measurements of these ratios are therefore highly desirable.

Within the quark model, there are two $\lambda$-mode $1D$-wave states, $|\Xi_c~1^2D_\lambda\frac{3}{2}^+\rangle$ and $|\Xi_c~1^2D_\lambda\frac{5}{2}^+\rangle$. Various theoretical studies favor assigning the $\Xi_c(3055)^{+(0)}$ and $\Xi_c(3080)^{+(0)}$ to these two configurations, respectively.
Recently, the LHCb measurement determined the spin-parity quantum numbers of the
$\Xi_c(3055)^{+(0)}$ states to be $J^P=3/2^+$ through the decay chain
$\Xi_b^{0(-)}\to\Xi_c(3055)^{+(0)}\pi^-$, followed by
$\Xi_c(3055)^{+(0)}\to D^{+(0)}\Lambda$, supporting their interpretation
as $|\Xi_c~1^2D_\lambda\frac{3}{2}^+\rangle$~\cite{LHCb:2024eyx}.
In addition, the LHCb Collaboration reported their measurements of the
branching fraction ratios
$\frac{\mathcal{B}(\Xi_b^{0} \to \Xi_c^+(3080)\pi^-)
\mathcal{B}(\Xi_c^+(3080) \to D^{+}\Lambda)}
{\mathcal{B}(\Xi_b^{0} \to \Xi_c^+(3055)\pi^-)
\mathcal{B}(\Xi_c^+(3055) \to D^{+}\Lambda)}
=0.045\pm0.023\pm0.006$,
and
$\frac{\mathcal{B}(\Xi_b^{-} \to \Xi_c^0(3080)\pi^-)
\mathcal{B}(\Xi_c^0(3080) \to D^{0}\Lambda)}
{\mathcal{B}(\Xi_b^{-} \to \Xi_c^0(3055)\pi^-)
\mathcal{B}(\Xi_c^0(3055) \to D^{0}\Lambda)}
=0.14\pm0.06\pm0.04$~\cite{LHCb:2024eyx}.
Combining the central values $\frac{\mathcal{B}(\Xi_c^+(3055) \to D^{+}\Lambda)}
{\mathcal{B}(\Xi_c^+(3055) \to \Sigma_c^{++}K^-)}
=5.09$ and
$\frac{\mathcal{B}(\Xi_c^+(3080) \to D^{+}\Lambda)}
{\mathcal{B}(\Xi_c^+(3080) \to \Sigma_c^{++}K^-)}
=1.29$ measured by the Belle Collaboration
~\cite{Belle:2016tai}
and the central value $\frac{\mathcal{B}(\Xi_c^+(3080) \to \Sigma_c^{++}K^-)}
{\mathcal{B}(\Xi_c^+(3055) \to \Sigma_c^{++}K^-)}
=0.09$ predicted in the chiral quark model~\cite{Yao:2018jmc},
we estimate
\begin{eqnarray}
\frac{\mathcal{B}(\Xi_b^{0}\to\Xi_c^+(3080)\pi^-)}
{\mathcal{B}(\Xi_b^{0}\to\Xi_c^+(3055)\pi^-)}
&\simeq&1.95\pm1.00\pm0.26,
\nonumber\\
\frac{\mathcal{B}(\Xi_b^{-}\to\Xi_c^0(3080)\pi^-)}
{\mathcal{B}(\Xi_b^{-}\to\Xi_c^0(3055)\pi^-)}
&\simeq&6.09\pm4.35\pm1.74.
\end{eqnarray}
The central value of the former ratio is close to our predicted value $\frac{\mathcal{B}(\Xi_b^{0}\to\Xi_c^+(3080)\pi^-)}
{\mathcal{B}(\Xi_b^{0}\to\Xi_c^+(3055)\pi^-)}=\frac{\mathcal{B}(\Xi_b^{-}\to\Xi_c^0(3080)\pi^-)}
{\mathcal{B}(\Xi_b^{-}\to\Xi_c^0(3055)\pi^-)}\simeq1.11$.

We further calculate
the asymmetry parameter for the
$\Xi_b^{0(-)}\to\Xi_c(3055)^{+(0)}\pi^-$ decays and obtain
\begin{eqnarray}
\alpha(\Xi_b^{0(-)}\to\Xi_c(3055)^{+(0)}\pi^-)
\simeq -0.55,
\end{eqnarray}
whose magnitude is smaller than the measured values. % notably
$\alpha(\Xi_b^{0(-)}\to\Xi_c(3055)^{+(0)}\pi^-)
=-0.92\pm0.10\pm0.05\,(-0.92\pm0.16\pm0.22)$ from LHCb~\cite{LHCb:2024eyx}.

\subsection{$\Xi_b\rightarrow \Xi_c(2P,1F,2D) h^-$}

The $\lambda$-mode excitations of $\bar{3}_F$ family include  two $2P$ states $|\Xi_c~2^2P_\lambda\frac{1}{2}^-\rangle$ and
$|\Xi_c~2^2P_\lambda\frac{3}{2}^-\rangle$, two $1F$ states $|\Xi_c~1^2F_\lambda\frac{5}{2}^-\rangle$ and $|\Xi_c~1^2F_\lambda\frac{7}{2}^-\rangle$, and two $2D$-wave states $|\Xi_c~2^2D_\lambda\frac{3}{2}^+\rangle$ and
$|\Xi_c~2^2D_\lambda\frac{5}{2}^+\rangle$.
Using the masses predicted in Ref.~\cite{Ebert:2011kk}, we calculate the branching fractions of
$\Xi_b^{0(-)} \to \Xi_c^{+(0)}(2P_\lambda,1F_\lambda,2D_\lambda)h^-$,
where $h^-=\pi^-,\rho^-,K^-,K^{-},D^-,D^{-},D_s^{-},D_s^{*-}$. The results are given in Table~\ref{result3}.
 The branching fractions for
$\Xi_b^{0(-)} \to \Xi_c^{+(0)}(2P_\lambda,1F_\lambda,2D_\lambda)\pi^-/\rho^-$ reach the order of $10^{-3}$.

It is worth emphasizing that the $\Xi_c(3123)$ state, first observed in the $\Lambda_c^+K^-\pi^+$ invariant-mass spectrum in 2008 by the $BABAR$ collaboration~\cite{BaBar:2007zjt}, may be assigned to a $\lambda$-mode $2P$-wave excitation, although its measured mass is about $50$--$70$ MeV lower than the quark model predictions~\cite{Ebert:2011kk,Weng:2024roa}. In particular, it has been suggested as a candidate for either the $|\Xi_c~2^2P_\lambda\frac{1}{2}^-\rangle$ or $|\Xi_c~2^2P_\lambda\frac{3}{2}^-\rangle$ state~\cite{Chen:2014nyo,Yang:2023fsc}. According to theoretical studies~\cite{Chen:2014nyo}, these two $\lambda$-mode $2P$-wave states are expected to decay predominantly into the $D^+\Lambda^0$ and $D^{*+}\Lambda^0$ channels. Therefore, the $\Xi_c(3123)$ may be experimentally reconstructed through the decay chains $\Xi_b^{0(-)}\to\Xi_c(3123)^{+(0)}\pi^-$, followed by $\Xi_c(3123)^+\to D^+\Lambda^0$ or $D^{\ast+}\Lambda^0$. Searches for these decay chains would provide a useful test of the possible $\lambda$-mode $2P$-wave interpretation of the $\Xi_c(3123)$.

With the large data samples expected at LHCb in the coming years, searches for these higher-lying excited $\Xi_c$ states may become experimentally feasible. Motivated by this prospect, we further investigate the weak production of the $\lambda$-mode $1F$- and $2D$-wave $\Xi_c$ states in the $\Xi_b^{0(-)}\to\Xi_c^{(*)+(0)}\pi^-$ decays.
For simplicity, we define the
ratio
$R_h^{0(-)}=\frac{\mathcal B[\Xi_b^{0(-)}\to\Xi_c^{*+(0)}h^-]}
{\mathcal B[\Xi_b^{0(-)}\to\Xi_c^{+(0)}h^-]}$.
For the $1F$- and $2D$-wave states, the predicted ratios between $\Xi_b^{0(-)}\to\Xi_c^{(*)+(0)}\pi^-$ and $\Xi_b^{0(-)}\to\Xi_c^{+(0)}\pi^-$ are predicted to be
\begin{align}
R_\pi^{0(-)}(1^2F_\lambda\,5/2^-)
&\simeq 0.23\;(0.23), \nonumber\\
R_\pi^{0(-)}(1^2F_\lambda\,7/2^-)
&\simeq 0.31\;(0.30), \nonumber\\
R_\pi^{0(-)}(2^2D_\lambda\,3/2^+)
&\simeq 0.25\;(0.24), \nonumber\\
R_\pi^{0(-)}(2^2D_\lambda\,5/2^+)
&\simeq 0.26\;(0.26).
\label{orbital:ratios}
\end{align}
These sizable ratios indicate that the weak decays of $\Xi_b$ baryons may provide promising production channels for searching for the higher-lying $\lambda$-mode $1F$- and $2D$-wave $\Xi_c$ states in future LHCb experiments.

\subsection{$\Xi_b\rightarrow \Xi_c(2S,3S) h^-$}

In the flavor-antitriplet quark-model basis, the first and second
radial excitations of the $\Xi_c$ baryon are denoted by
$|\Xi_c\,2^2S_\lambda\,\frac{1}{2}^+\rangle$ and
$|\Xi_c\,3^2S_\lambda\,\frac{1}{2}^+\rangle$, respectively.
Both states have $l_\rho=l_\lambda=0$ and light-quark spin $s_\ell=0$,
with radial node numbers $n_\lambda=1$ and $2$, respectively.
Their production in $\Xi_b$ decays therefore provides a probe of
the radial structure of the baryon wave functions.
Quark-model studies of the mass spectrum and decay properties
favor interpreting $\Xi_c(2970)^+$ as a $2S$ excitation
~\cite{Li:2021kfb,Hu:2025brq}.
This assignment is also supported by Belle's angular-distribution
and decay-ratio analyses, which favor $J^P=1/2^+$ with
$s_\ell=0$~\cite{Belle:2020tom}.

With this assignment, the branching fractions for
$\Xi_b^0\to\Xi_c(2S)^+h^-$ are predicted to be
\begin{equation}\label{radial:2S_rates}
\big(\mathcal B_{\pi^-},\mathcal B_{\rho^-},
\mathcal B_{D_s^-},\mathcal B_{D_s^{*-}}\big)_{2S}
\simeq(5.46,\,5.10,\,
2.79,\,2.18)\times10^{-3}.
\end{equation}
These branching fractions are of the same order of magnitude
as those predicted with the LFQM
~\cite{Li:2021kfb,Patel:2026skc}.
In particular, the branching fraction for
$\Xi_b^0\to\Xi_c(2S)^+\pi^-$ is approximately $1.2$ times
that for $\Xi_b^0\to\Xi_c^+\pi^-$, indicating that production
of the first radial excitation need not be suppressed
relative to the ground state in this channel.

The higher $3S$ excitation is treated as a predicted state, with the mass $M[\Xi_c(3S)]=3323$ MeV taken from
Ref.~\cite{Ebert:2011kk}. Using the branching fractions listed in Tables~\ref{result1}--\ref{result3}, we find
\begin{align}
(R_\pi^{0},R_\rho^0)_{3S}&\simeq(0.26,\,0.19),\\
(R_\pi^-,R_\rho^-)_{3S}&\simeq(0.26,\,0.19).
\end{align}
%In contrast, we obtain $\mathcal B[\Xi_b^0\to\Xi_c(3S)^+D_s^-]=9.3^{+1.6+4.5}_{-0.7-3.9}\times10^{-5}$ and $\mathcal B[\Xi_b^0\to\Xi_c(3S)^+D_s^{*-}]=4.0^{+0.7+1.9}_{-0.3-1.7}\times10^{-5}$.
The larger production rates therefore favor the pion- and rho-emission modes for searches for the $\Xi_c(3S)$ state.
%Their experimental sensitivity, however, also depends on the subsequent strong-decay branching fractions and reconstruction efficiencies.

\begin{table*}[htbp]
\caption{Branching fractions of the
$\Xi_b^- \rightarrow \Xi_c^{0(*)} h^-$ processes
($h^-=\pi^-$, $\rho^-$, $K^-$, $K^{*-}$,
$D^-$, $D^{*-}$, $D_s^-$, $D_s^{*-}$).
The first error of our predictions comes from
$a_1$ in Eq.~(\ref{a1}),
the second one comes from
the harmonic-oscillator parameters $\beta$ and $\beta_\rho$
in Eqs.~(\ref{beta_mes}) and~(\ref{alpha_rho}).
$M_f$ stands for the mass of the final state
$\Xi_c^{(*)}$.}
\label{result3}
\centering
\renewcommand{\arraystretch}{1.2}
\setlength{\tabcolsep}{5pt}
\begin{tabular*}{\textwidth}{@{\extracolsep{\fill}}cccccc@{}}
\hline\hline

State & $M_f$ (MeV)
& $10^{3}\mathcal{B}_{\pi^-}$
& $10^{3}\mathcal{B}_{\rho^-}$
& $10^{4}\mathcal{B}_{K^-}$
& $10^{4}\mathcal{B}_{K^{*-}}$\\
\hline

$|\Xi_c ~1^2P_{\lambda} \frac{1}{2}^- \rangle$
& 2794
& $4.89^{+0.83+2.17}_{-0.39-2.05}$
& $5.53^{+0.94+2.32}_{-0.44-2.19}$
& $2.66^{+0.45+1.16}_{-0.21-1.09}$
& $3.05^{+0.52+1.26}_{-0.25-1.20}$\\

$|\Xi_c ~1^2P_{\lambda} \frac{3}{2}^- \rangle$
& 2820
& $8.33^{+1.42+3.45}_{-0.67-3.33}$
& $8.57^{+1.46+3.41}_{-0.69-3.27}$
& $4.45^{+0.76+1.81}_{-0.36-1.75}$
& $4.58^{+0.78+1.79}_{-0.37-1.72}$\\

$|\Xi_c ~2^2S_{\lambda} \frac{1}{2}^+ \rangle$
& 2966
& $5.83^{+0.99+1.97}_{-0.47-1.80}$
& $5.44^{+0.93+1.82}_{-0.44-1.60}$
& $3.06^{+0.52+1.03}_{-0.25-0.93}$
& $2.85^{+0.49+0.95}_{-0.23-0.83}$\\

$|\Xi_c ~1^2D_{\lambda\lambda} \frac{3}{2}^+ \rangle$
& 3061
& $4.16^{+0.71+1.39}_{-0.33-1.23}$
& $4.26^{+0.73+1.41}_{-0.34-1.21}$
& $2.20^{+0.38+0.73}_{-0.18-0.64}$
& $2.29^{+0.39+0.76}_{-0.18-0.65}$\\

$|\Xi_c ~1^2D_{\lambda\lambda} \frac{5}{2}^+ \rangle$
& 3080
& $4.62^{+0.79+1.29}_{-0.37-1.53}$
& $4.93^{+0.84+1.35}_{-0.40-1.64}$
& $2.37^{+0.40+0.66}_{-0.19-0.79}$
& $2.59^{+0.44+0.70}_{-0.21-0.86}$\\

$|\Xi_c ~2^2P_{\lambda} \frac{1}{2}^- \rangle$
& 3179~\cite{Ebert:2011kk}
& $2.60^{+0.44+0.71}_{-0.21-0.89}$
& $2.49^{+0.42+0.70}_{-0.20-0.87}$
& $1.33^{+0.23+0.37}_{-0.11-0.46}$
& $1.31^{+0.22+0.37}_{-0.10-0.46}$\\

$|\Xi_c ~2^2P_{\lambda} \frac{3}{2}^- \rangle$
& 3201~\cite{Ebert:2011kk}
& $4.23^{+0.72+1.20}_{-0.34-1.50}$
& $4.14^{+0.71+1.22}_{-0.33-1.49}$
& $2.13^{+0.36+0.61}_{-0.17-0.76}$
& $2.14^{+0.36+0.64}_{-0.17-0.77}$\\

$|\Xi_c ~1^2F_{\lambda} \frac{5}{2}^- \rangle$
& 3278~\cite{Ebert:2011kk}
& $1.17^{+0.20+0.37}_{-0.09-0.44}$
& $1.08^{+0.18+0.37}_{-0.09-0.42}$
& $0.58^{+0.10+0.19}_{-0.05-0.22}$
& $0.55^{+0.09+0.19}_{-0.04-0.22}$\\

$|\Xi_c ~1^2F_{\lambda} \frac{7}{2}^- \rangle$
& 3292~\cite{Ebert:2011kk}
& $1.52^{+0.26+0.49}_{-0.12-0.58}$
& $1.40^{+0.24+0.48}_{-0.11-0.55}$
& $0.76^{+0.13+0.25}_{-0.06-0.29}$
& $0.71^{+0.12+0.25}_{-0.06-0.28}$\\

$|\Xi_c ~3^2S_{\lambda} \frac{1}{2}^+ \rangle$
& 3323~\cite{Ebert:2011kk}
& $1.28^{+0.22+0.48}_{-0.10-0.51}$
& $0.97^{+0.17+0.39}_{-0.08-0.40}$
& $0.63^{+0.11+0.24}_{-0.05-0.25}$
& $0.48^{+0.08+0.20}_{-0.04-0.20}$\\

$|\Xi_c ~2^2D_{\lambda\lambda} \frac{3}{2}^+ \rangle$
& 3388~\cite{Ebert:2011kk}
& $1.22^{+0.21+0.48}_{-0.10-0.50}$
& $1.03^{+0.18+0.44}_{-0.08-0.43}$
& $0.60^{+0.10+0.24}_{-0.05-0.25}$
& $0.52^{+0.09+0.22}_{-0.04-0.22}$\\

$|\Xi_c ~2^2D_{\lambda\lambda} \frac{5}{2}^+ \rangle$
& 3407~\cite{Ebert:2011kk}
& $1.28^{+0.22+0.59}_{-0.10-0.56}$
& $1.11^{+0.19+0.54}_{-0.09-0.49}$
& $0.61^{+0.10+0.29}_{-0.05-0.27}$
& $0.55^{+0.09+0.27}_{-0.04-0.24}$\\

\hline\hline

State & $M_f$ (MeV)
& $10^{4}\mathcal{B}_{D^-}$
& $10^{4}\mathcal{B}_{D^{*-}}$
& $10^{3}\mathcal{B}_{D_s^-}$
& $10^{3}\mathcal{B}_{D_s^{*-}}$\\
\hline

$|\Xi_c ~1^2P_{\lambda} \frac{1}{2}^- \rangle$
& 2794
& $2.66^{+0.45+0.94}_{-0.21-0.84}$
& $4.39^{+0.75+1.51}_{-0.35-1.32}$
& $5.14^{+0.88+1.79}_{-0.41-1.58}$
& $7.98^{+1.36+2.72}_{-0.64-2.35}$\\

$|\Xi_c ~1^2P_{\lambda} \frac{3}{2}^- \rangle$
& 2820
& $3.86^{+0.66+1.29}_{-0.31-1.12}$
& $3.69^{+0.63+1.23}_{-0.30-1.05}$
& $7.20^{+1.23+2.39}_{-0.58-2.05}$
& $6.82^{+1.16+2.26}_{-0.55-1.90}$\\

$|\Xi_c ~2^2S_{\lambda} \frac{1}{2}^+ \rangle$
& 2966
& $1.69^{+0.29+0.46}_{-0.14-0.57}$
& $1.37^{+0.23+0.38}_{-0.11-0.47}$
& $2.98^{+0.51+0.82}_{-0.24-1.01}$
& $2.34^{+0.40+0.66}_{-0.19-0.80}$\\

$|\Xi_c ~1^2D_{\lambda\lambda} \frac{3}{2}^+ \rangle$
& 3061
& $1.07^{+0.18+0.30}_{-0.09-0.37}$
& $1.41^{+0.24+0.41}_{-0.11-0.49}$
& $1.86^{+0.32+0.53}_{-0.15-0.64}$
& $2.23^{+0.38+0.66}_{-0.18-0.78}$\\

$|\Xi_c ~1^2D_{\lambda\lambda} \frac{5}{2}^+ \rangle$
& 3080
& $0.86^{+0.15+0.28}_{-0.07-0.32}$
& $1.14^{+0.19+0.40}_{-0.09-0.44}$
& $1.39^{+0.24+0.48}_{-0.11-0.53}$
& $1.66^{+0.28+0.61}_{-0.13-0.65}$\\

$|\Xi_c ~2^2P_{\lambda} \frac{1}{2}^- \rangle$
& 3179~\cite{Ebert:2011kk}
& $0.36^{+0.06+0.13}_{-0.03-0.13}$
& $0.41^{+0.07+0.15}_{-0.03-0.15}$
& $0.57^{+0.10+0.20}_{-0.05-0.21}$
& $0.58^{+0.10+0.21}_{-0.05-0.22}$\\

$|\Xi_c ~2^2P_{\lambda} \frac{3}{2}^- \rangle$
& 3201~\cite{Ebert:2011kk}
& $0.46^{+0.08+0.19}_{-0.04-0.19}$
& $0.52^{+0.09+0.22}_{-0.04-0.21}$
& $0.69^{+0.12+0.29}_{-0.06-0.28}$
& $0.68^{+0.12+0.29}_{-0.05-0.27}$\\

$|\Xi_c ~1^2F_{\lambda} \frac{5}{2}^- \rangle$
& 3278~\cite{Ebert:2011kk}
& $0.078^{+0.013+0.040}_{-0.006-0.034}$
& $0.070^{+0.012+0.038}_{-0.006-0.031}$
& $0.104^{+0.018+0.055}_{-0.008-0.046}$
& $0.077^{+0.013+0.044}_{-0.006-0.035}$\\

$|\Xi_c ~1^2F_{\lambda} \frac{7}{2}^- \rangle$
& 3292~\cite{Ebert:2011kk}
& $0.097^{+0.017+0.050}_{-0.008-0.043}$
& $0.085^{+0.015+0.047}_{-0.007-0.038}$
& $0.128^{+0.022+0.069}_{-0.010-0.057}$
& $0.092^{+0.016+0.052}_{-0.007-0.042}$\\

$|\Xi_c ~3^2S_{\lambda} \frac{1}{2}^+ \rangle$
& 3323~\cite{Ebert:2011kk}
& $0.071^{+0.012+0.035}_{-0.006-0.030}$
& $0.036^{+0.006+0.018}_{-0.003-0.015}$
& $0.094^{+0.016+0.046}_{-0.008-0.039}$
& $0.042^{+0.007+0.020}_{-0.003-0.017}$\\

$|\Xi_c ~2^2D_{\lambda\lambda} \frac{3}{2}^+ \rangle$
& 3388~\cite{Ebert:2011kk}
& $0.052^{+0.009+0.026}_{-0.004-0.022}$
& $0.038^{+0.007+0.019}_{-0.003-0.016}$
& $0.065^{+0.011+0.032}_{-0.005-0.027}$
& $0.038^{+0.007+0.018}_{-0.003-0.016}$\\

$|\Xi_c ~2^2D_{\lambda\lambda} \frac{5}{2}^+ \rangle$
& 3407~\cite{Ebert:2011kk}
& $0.033^{+0.006+0.022}_{-0.003-0.016}$
& $0.023^{+0.004+0.015}_{-0.002-0.011}$
& $0.036^{+0.006+0.024}_{-0.003-0.018}$
& $0.019^{+0.003+0.012}_{-0.002-0.009}$\\

\hline\hline
\end{tabular*}
\end{table*}

\begin{table*}[htbp]
\begin{center}
\caption{\label{result4}
Decay asymmetry parameters $\alpha$ (in units of $10^{-2}$)
of the $\Xi_b\rightarrow \Xi_c h^-$ processes
($h^-=\pi^-$, $\rho^-$, $K^-$, $K^{*-}$,
$D^-$, $D^{*-}$, $D_s^-$, $D_s^{*-}$).
Our predictions are compared with those obtained
in other theoretical approaches.}

\begin{tabular}{lcccccc}
\hline\hline
Decay modes
& $\alpha$ (Our)
&LFQM \cite{Chua:2019yqh}
&LFQM ~\cite{Li:2021kfb}
&NQM ~\cite{Cheng:1996cs}
&RQM ~\cite{Ivanov:1997ra,Ivanov:1997hi}\\
\hline

$\Xi_b^0 \rightarrow \Xi_c^+ \pi^-$
& $-56.7$
& $-99.98^{+5.73}_{-0.00}$
& $-100$
& $-100$
& $-100$
& \\

$\Xi_b^0 \rightarrow \Xi_c^+ K^-$
& $-61.3$
& $-99.96^{+6.10}_{-0.00}$
& $-88$
& & & \\

$\Xi_b^0 \rightarrow \Xi_c^+ D^-$
& $-83.4$
& $-99.29^{+9.61}_{-0.71}$
& $-98.3$
& & & \\

$\Xi_b^0 \rightarrow \Xi_c^+ D_s^-$
& $-89.3$
& $-98.99^{+10.34}_{-1.01}$
& $-97.8$
& & & \\

$\Xi_b^0 \rightarrow \Xi_c^+ \rho^-$
& $-40.4$
& $-86.61^{+6.57}_{-1.09}$
& $-79.2$
& $-88$
& & \\

$\Xi_b^0 \rightarrow \Xi_c^+ K^{\ast-}$
& $-41.8$
& $-82.52^{+7.04}_{-1.38}$
& $-73.7$
& & & \\

$\Xi_b^0 \rightarrow \Xi_c^+ D^{\ast-}$
& $-14.2$
& $-35.98^{+7.78}_{-5.72}$
& $-23.9$
& & & \\

$\Xi_b^0 \rightarrow \Xi_c^+ D_s^{\ast-}$
& $-17.8$
& $-31.84^{+7.78}_{-5.72}$
& $-20.6$
& $-36$
& & \\

\hline

$\Xi_b^- \rightarrow \Xi_c^0 \pi^-$
& $-56.7$
& $-99.98^{+5.73}_{-0.00}$
& $-100$
& $-100$
& $-97$
& \\

$\Xi_b^- \rightarrow \Xi_c^0 K^-$
& $-61.4$
& $-99.96^{+6.10}_{-0.00}$
& $-100$
& & & \\

$\Xi_b^- \rightarrow \Xi_c^0 D^-$
& $-83.4$
& $-99.29^{+9.61}_{-0.71}$
& $-98.3$
& & & \\

$\Xi_b^- \rightarrow \Xi_c^0 D_s^-$
& $-89.4$
& $-98.99^{+10.34}_{-1.01}$
& $-97.8$
& $-99$
& & \\

$\Xi_b^- \rightarrow \Xi_c^0 \rho^-$
& $-40.4$
& $-86.61^{+6.57}_{-1.09}$
& $-79.2$
& $-88$
& & \\

$\Xi_b^- \rightarrow \Xi_c^0 K^{\ast-}$
& $-41.7$
& $-82.52^{+7.04}_{-1.38}$
& $-73.7$
& & & \\

$\Xi_b^- \rightarrow \Xi_c^0 D^{\ast-}$
& $-14.1$
& $-36.00^{+8.09}_{-5.51}$
& $-23.9$
& & & \\

$\Xi_b^- \rightarrow \Xi_c^0 D_s^{\ast-}$
& $-17.8$
& $-31.85^{+7.78}_{-5.73}$
& $-20.6$
& $-36$
& & \\

\hline\hline
\end{tabular}
\end{center}
\end{table*}

\begin{table*}[htbp]
\caption{Decay asymmetry parameters $\alpha$ (in units of $10^{-2}$)
of the $\Xi_b^0 \rightarrow \Xi_c^{+(*)} h^-$ processes
($h^-=\pi^-$, $\rho^-$, $K^-$, $K^{*-}$,
$D^-$, $D^{*-}$, $D_s^-$, $D_s^{*-}$).}\label{result5}
\begin{ruledtabular}
\begin{tabular}{lccccccccc}
State & Mass (MeV)
& $\alpha_{\pi^-}$
& $\alpha_{\rho^-}$
& $\alpha_{K^-}$
& $\alpha_{K^{*-}}$
& $\alpha_{D^-}$
& $\alpha_{D^{*-}}$
& $\alpha_{D_s^-}$
& $\alpha_{D_s^{*-}}$\\
\hline

$|\Xi_c ~1^2P_{\lambda} \frac{1}{2}^- \rangle$
& 2792
& $-55.6$ & $-36.6$ & $-59.9$ & $-37.2$
& $-79.6$ & $-11.3$ & $-84.9$ & $-13.5$\\

$|\Xi_c ~1^2P_{\lambda} \frac{3}{2}^- \rangle$
& 2817
& $-60.0$ & $-61.1$ & $-64.9$ & $-65.9$
& $-88.9$ & $-89.6$ & $-94.3$ & $-94.6$\\

$|\Xi_c ~2^2S_{\lambda} \frac{1}{2}^+ \rangle$
& 2965
& $-58.9$ & $-60.8$ & $-63.5$ & $-65.3$
& $-86.4$ & $-88.8$ & $-91.7$ & $-93.8$\\

$|\Xi_c ~1^2D_{\lambda\lambda} \frac{3}{2}^+ \rangle$
& 3055
& $-55.2$ & $-33.9$ & $-59.1$ & $-34.0$
& $-76.8$ & $-9.8$ & $-81.1$ & $-11.1$\\

$|\Xi_c ~1^2D_{\lambda\lambda} \frac{5}{2}^+ \rangle$
& 3077
& $-63.0$ & $-45.9$ & $-68.1$ & $-47.5$
& $-93.7$ & $-24.1$ & $-98.0$ & $-30.4$\\

$|\Xi_c ~2^2P_{\lambda} \frac{1}{2}^- \rangle$
& 3179~\cite{Ebert:2011kk}
& $-56.8$ & $-35.4$ & $-60.8$ & $-35.7$
& $-80.3$ & $-11.8$ & $-84.7$ & $-13.4$\\

$|\Xi_c ~2^2P_{\lambda} \frac{3}{2}^- \rangle$
& 3201~\cite{Ebert:2011kk}
& $-61.7$ & $-43.0$ & $-66.5$ & $-44.1$
& $-91.6$ & $-21.6$ & $-96.3$ & $-26.7$\\

$|\Xi_c ~1^2F_{\lambda} \frac{5}{2}^- \rangle$
& 3278~\cite{Ebert:2011kk}
& $-60.3$ & $-40.0$ & $-64.8$ & $-40.7$
& $-86.6$ & $-18.2$ & $-91.0$ & $-21.6$\\

$|\Xi_c ~1^2F_{\lambda} \frac{7}{2}^- \rangle$
& 3292~\cite{Ebert:2011kk}
& $-60.5$ & $-40.0$ & $-64.9$ & $-40.7$
& $-86.8$ & $-18.3$ & $-91.1$ & $-21.7$\\

$|\Xi_c ~3^2S_{\lambda} \frac{1}{2}^+ \rangle$
& 3323~\cite{Ebert:2011kk}
& $-60.4$ & $-62.5$ & $-64.8$ & $-67.0$
& $-88.7$ & $-91.8$ & $-93.5$ & $-96.2$\\

$|\Xi_c ~2^2D_{\lambda\lambda} \frac{3}{2}^+ \rangle$
& 3388~\cite{Ebert:2011kk}
& $-55.9$ & $-32.2$ & $-59.6$ & $-32.0$
& $-75.6$ & $-9.3$ & $-78.5$ & $-9.5$\\

$|\Xi_c ~2^2D_{\lambda\lambda} \frac{5}{2}^+ \rangle$
& 3407~\cite{Ebert:2011kk}
& $-64.7$ & $-45.6$ & $-69.6$ & $-47.1$
& $-96.6$ & $-31.5$ & $-99.6$ & $-40.2$\\

\end{tabular}
\end{ruledtabular}\end{table*}

\begin{table*}[htbp]
\caption{Decay asymmetry parameters $\alpha$ (in units of $10^{-2}$)
of the $\Xi_b^- \rightarrow \Xi_c^{0(*)} h^-$ processes
($h^-=\pi^-$, $\rho^-$, $K^-$, $K^{*-}$,
$D^-$, $D^{*-}$, $D_s^-$, $D_s^{*-}$).}\label{result6}
\begin{ruledtabular}
\begin{tabular}{cccccccccc}
State & Mass (MeV)
& $\alpha_{\pi^-}$
& $\alpha_{\rho^-}$
& $\alpha_{K^-}$
& $\alpha_{K^{*-}}$
& $\alpha_{D^-}$
& $\alpha_{D^{*-}}$
& $\alpha_{D_s^-}$
& $\alpha_{D_s^{*-}}$\\
\hline

$|\Xi_c ~1^2P_{\lambda} \frac{1}{2}^- \rangle$
& 2791
& $-55.7$ & $-36.6$ & $-59.9$ & $-37.2$
& $-79.7$ & $-11.3$ & $-84.9$ & $-13.5$\\

$|\Xi_c ~1^2P_{\lambda} \frac{3}{2}^- \rangle$
& 2816
& $-60.0$ & $-61.1$ & $-64.9$ & $-65.8$
& $-89.0$ & $-89.5$ & $-94.4$ & $-94.5$\\

$|\Xi_c ~2^2S_{\lambda} \frac{1}{2}^+ \rangle$
& 2966
& $-58.9$ & $-60.7$ & $-63.5$ & $-65.3$
& $-86.4$ & $-88.7$ & $-91.7$ & $-93.8$\\

$|\Xi_c ~1^2D_{\lambda\lambda} \frac{3}{2}^+ \rangle$
& 3061
& $-55.2$ & $-33.9$ & $-59.2$ & $-34.0$
& $-76.8$ & $-9.8$ & $-81.1$ & $-11.1$\\

$|\Xi_c ~1^2D_{\lambda\lambda} \frac{5}{2}^+ \rangle$
& 3077
& $-63.0$ & $-45.8$ & $-68.1$ & $-47.5$
& $-93.8$ & $-24.0$ & $-98.1$ & $-30.3$\\

$|\Xi_c ~2^2P_{\lambda} \frac{1}{2}^- \rangle$
& 3179~\cite{Ebert:2011kk}
& $-56.8$ & $-35.4$ & $-60.8$ & $-35.7$
& $-80.3$ & $-11.8$ & $-84.7$ & $-13.4$\\

$|\Xi_c ~2^2P_{\lambda} \frac{3}{2}^- \rangle$
& 3201~\cite{Ebert:2011kk}
& $-61.8$ & $-42.9$ & $-66.5$ & $-44.1$
& $-91.6$ & $-21.5$ & $-96.3$ & $-26.6$\\

$|\Xi_c ~1^2F_{\lambda} \frac{5}{2}^- \rangle$
& 3278~\cite{Ebert:2011kk}
& $-60.3$ & $-39.9$ & $-64.8$ & $-40.6$
& $-86.6$ & $-18.2$ & $-91.0$ & $-21.5$\\

$|\Xi_c ~1^2F_{\lambda} \frac{7}{2}^- \rangle$
& 3292~\cite{Ebert:2011kk}
& $-60.5$ & $-40.0$ & $-64.9$ & $-40.7$
& $-86.8$ & $-18.3$ & $-91.1$ & $-21.7$\\

$|\Xi_c ~3^2S_{\lambda} \frac{1}{2}^+ \rangle$
& 3323~\cite{Ebert:2011kk}
& $-60.4$ & $-65.3$ & $-64.8$ & $-69.8$
& $-88.7$ & $-96.4$ & $-93.5$ & $-99.5$\\

$|\Xi_c ~2^2D_{\lambda\lambda} \frac{3}{2}^+ \rangle$
& 3388~\cite{Ebert:2011kk}
& $-55.9$ & $-32.2$ & $-59.6$ & $-32.0$
& $-75.6$ & $-9.3$ & $-78.5$ & $-9.5$\\

$|\Xi_c ~2^2D_{\lambda\lambda} \frac{5}{2}^+ \rangle$
& 3407~\cite{Ebert:2011kk}
& $-64.7$ & $-45.6$ & $-69.6$ & $-47.0$
& $-96.6$ & $-31.3$ & $-99.6$ & $-39.9$\\

\end{tabular}
\end{ruledtabular}\end{table*}

%%%%==============================================================================================%%%%
\section{Summary}\label{SUM}

In this work, we studied the color-favored two-body nonleptonic decays $\Xi_b\to\Xi_c^{(*)}h^-$ in the constituent quark model, with the meson
$h^-=\pi^-,\rho^-,K^-,K^{*-},D^-,D^{*-},D_s^-$, and $D_s^{*-}$. The final-state charmed baryons include the ground-state
$\Xi_c$ and its $\lambda$-mode excitations in the flavor-antitriplet representation. Our calculations provide
systematic predictions for the production of both established and yet-unobserved $\Xi_c$ states in  $\Xi_b\to\Xi_c^{(*)}h^-$  decays.

For ground-state $\Xi_c$ production, the $\pi^-$, $\rho^-$, and $D_s^-$ emission channels typically have branching fractions
at the level of $10^{-3}$, while the $D_s^{*-}$ modes can reach the $10^{-2}$ level. In particular, we obtain
$\mathcal{B}(\Xi_b^0\to\Xi_c^+D_s^-)=8.11\times10^{-3}$ and $\mathcal{B}(\Xi_b^-\to\Xi_c^0D_s^-)=8.66\times10^{-3}$,
and the predicted branching-fraction ratio of about $0.936$, which is in good agreement with the experimental data.

In the literature, the $\Xi_c(2790)$ and $\Xi_c(2815)$ are commonly interpreted as the
$1P$ states with $J^P=1/2^-$ and $3/2^-$, respectively, whereas the $\Xi_c(3055)$ and $\Xi_c(3080)$ are assigned to the two
$\lambda$-mode $1D$ states with $J^P=3/2^+$ and $5/2^+$. Under these assignments, the branching fractions of the $\pi^-$ emission channels for these
states are predicted to be $\mathcal{O}(10^{-3})$. Our predicted ratio $\frac{\mathcal{B}[\Xi_b^0\to\Xi_c(3080)^+\pi^-]}
     {\mathcal{B}[\Xi_b^0\to\Xi_c(3055)^+\pi^-]}\simeq 1.11$ is close to the value $1.95\pm1.00\pm0.26$ inferred from the experimental data.

The calculations further show that several higher-lying $2P$, $1F$, $2D$, $2S$, and $3S$ states can be
produced in the $\pi^-$ and $\rho^-$ emission channels with branching fractions of $\mathcal{O}(10^{-3})$. These sizable production
rates indicate that exclusive $\Xi_b$ decays may provide useful access to excited $\Xi_c$ baryons, especially through the
$\pi^-$ and $\rho^-$ emission modes.

We also systematically investigated the decay asymmetry parameters for the $\Xi_b\to\Xi_c^{(*)}h^-$ processes.
For several ground-state production channels, our predictions are smaller in magnitude than the corresponding
LFQM results. For the $\Xi_b^0\to\Xi_c^+(\pi^-,K^-,D_{(s)})$ decays,
we find that the asymmetry parameter depends significantly on the constituent quark masses of the emitted meson.

%%%%==============================================================================================%%%%
\section*{Acknowledgements }

This work was supported by the National Natural Science Foundation of China under Grants
No.12205026,  No.12575100, No.12235018, {No.12675102, and No.12175065}, and the Support Project for Young Teachers' Research and Innovation Abilities under Grant No.2025Q037.

%%%%==============================================================================================%%%%

%\end{spacing}

\end{document}